\documentclass[fleqn,usenatbib]{mnras}

\usepackage{newtxtext,newtxmath}
\usepackage{subcaption}
\usepackage{orcidlink}

\DeclareRobustCommand{\VAN}[3]{#2}
\let\VANthebibliography\thebibliography
\def\thebibliography{\DeclareRobustCommand{\VAN}[3]{##3}\VANthebibliography}

\usepackage{graphicx}	
\usepackage{amsmath}	
\usepackage[T1]{fontenc}
\usepackage{ae,aecompl}
\usepackage{hyperref}

\title[New Fast Stars from NIRSpec]{Improved Constraints on the Central Intermediate-Mass Black Hole in Omega Centauri via an Expanded High-Velocity Stellar Sample}

\author[Kameron Goold et al.]{
Kameron Goold$^{\orcidlink{0000-0002-7743-9906}}$$^{1}$\thanks{E-mail: Kameron.Goold@utah.edu},
Anil Seth$^{\orcidlink{0000-0003-0248-5470}}$$^{1}$\thanks{E-mail: aseth@astro.utah.edu},
Nadine Neumayer$^{\orcidlink{0000-0002-6922-2598}}$$^{2}$,
Maximilian Häberle$^{\orcidlink{0000-0002-5844-4443}}$$^{3}$,
Sebastian Kamann$^{\orcidlink{0000-0001-6604-0505}}$$^{4}$,
\newauthor
Mayte Alfaro$^{\orcidlink{0009-0008-1746-1213}}$$^{5}$,
Andrea Bellini$^{\orcidlink{0000-0003-3858-637X}}$$^{6}$,
Holger Baumgardt$^{\orcidlink{0000-0002-1959-6946}}$$^{7}$,
Isabella Carlton$^{\orcidlink{0000-0003-1172-5018}}$$^{1}$,
C. Clontz$^{\orcidlink{0009-0005-8057-003}}$$^{2}$,
\newauthor
Anja Feldmeier-Krause$^{\orcidlink{0000-0002-0160-7221}}$$^{8}$,
David Law$^{\orcidlink{0000-0002-9402-186X}}$$^{6}$,
Mattia Libralato$^{\orcidlink{0000-0001-9673-7397}}$$^{9}$,
Peter J. Smith$^{\orcidlink{0000-0002-7489-5244}}$$^{2,10}$,
Glenn van de Ven$^{\orcidlink{0000-0003-4546-7731}}$$^{8}$,
\newauthor
Zixian Wang$^{\orcidlink{0000-0003-2512-6892}}$$^{1}$,
Matthew Whitaker$^{\orcidlink{0009-0007-3015-9900}}$$^{1}$
\\
$^{1}$Department of Physics and Astronomy, University of Utah, Salt Lake City, UT 84112, USA\\
$^{2}$Max Planck Institute for Astronomy, Königstuhl 17, D-69117 Heidelberg, Germany\\
$^{3}$European Southern Observatory, Karl-Schwarzschild Strasse 285748, Garching, Germany\\
$^{4}$Astrophysics Research Institute, Liverpool John Moores University, 146 Brownlow Hill, Liverpool L3 5RF, UK\\
$^{5}$Centro de Investigación en Ciencias del Espacio y Física Teórica, Universidad Central de Chile, La Serena 1710164, Chile\\
$^{6}$Space Telescope Science Institute, 3700 San Martin Drive, Baltimore, MD 21218, USA\\
$^{7}$School of Mathematics and Physics, The University of Queensland, St. Lucia, 4072, QLD, Australia\\
$^{8}$Department of Astrophysics, University of Vienna, T\"urkenschanzstra{\ss}e 17, 1180 Vienna, Austria\\
$^{9}$INAF-Osservatorio Astronomico di Padova, Via dell'Osservatorio 5, 35122 Padova, Italy\\
$^{10}$Department of Physics and Astronomy, University of Heidelberg, Im Neuenheimer Feld 226, D-69120, Heidelberg, Germany\\
}

\date{Accepted XXX. Received YYY; in original form ZZZ}

\pubyear{\the\year{}}

\begin{document}
\label{firstpage}
\pagerange{\pageref{firstpage}--\pageref{lastpage}}
\maketitle

\begin{abstract}
The massive star cluster $\omega$~Centauri is a candidate for hosting an intermediate-mass black hole (IMBH). Previous proper-motion measurements revealed seven fast stars in the cluster centre, whose motions can be explained by an IMBH. We use JWST/NIRSpec integral-field spectroscopy to measure line-of-sight velocities for 102 stars within the central 3\arcsec{} of $\omega$~Centauri. Of the seven previously identified fast stars, five are covered by the NIRSpec observations, and their measured line-of-sight velocities confirm their membership in $\omega$~Centauri. The resulting line-of-sight velocity distribution has an intrinsic dispersion of $\sigma_{\rm los}=22.70^{+1.88}_{-1.67}~\mathrm{km\,s^{-1}}$. By combining these new velocity measurements with the existing proper motions, we determine cluster-frame three-dimensional velocities for the observed stars. Using the full three-dimensional velocity information, we update the velocities of five previously identified fast-stars and identify five additional candidates, each with a nominal speed exceeding the escape velocity of the cluster in the absence of an IMBH. From this sample of ten fast stars and an escape-velocity model that includes the cluster potential, we derive a lower limit on the central black-hole mass of $M_{\bullet,\min}=1.66^{+0.40}_{-0.16}\times10^{4}~M_\odot$. This expanded sample of fast-moving stars strengthens the dynamical evidence for an intermediate-mass black hole at the centre of $\omega$~Centauri.

\end{abstract}



\section{Introduction}\label{intro}

Intermediate-mass black holes, occupying the mass range between stellar-mass and supermassive black holes, are a key missing population in black hole demographics and may provide important constraints on black hole seed formation and the early growth of supermassive black holes \citep[e.g.][]{Greene2020}. Dense stellar systems such as globular clusters and nuclear star clusters are promising environments in which to search for IMBHs through their dynamical influence on nearby stars.

$\omega$~Centauri ($\omega$~Cen, NGC 5139) is the most massive globular cluster in the Milky Way \citep[$\sim 3.5 \times 10^6\,M_\odot$][]{Baumgardt2018} and exhibits a level of chemical and dynamical complexity not observed in typical globular clusters \citep[e.g.][]{Nitschai2023,Pechetti2024}. Its stellar populations show a star formation history spanning $>$3~Gyr and nearly 2 dex in metallicity and  multiple chemically distinct stellar subpopulations \citep{Johnson2010,Bellini2017,Clontz2024,Clontz2026,Wang2026}. Together with its retrograde orbit, these properties have led to the widely accepted interpretation that $\omega$~Cen is the stripped nucleus of an accreted dwarf galaxy rather than a classical globular cluster \citep[e.g.][]{Pfeffer2021,Limberg2022,Souza2026}. As the nearest likely nuclear star cluster remnant, $\omega$~Cen provides a unique laboratory for studying both galaxy assembly and the formation and evolution of massive black holes.

The internal kinematics of $\omega$~Cen have long been used to probe its mass distribution and dynamical structure \citep{Meylan1986,Merritt1997,vandeVen2006}. Recent surveys from the oMEGACat collaboration now provide hundreds of thousands of line-of-sight velocities and over a million proper motions in the central regions of the cluster \citep{Nitschai2023,Haberle2024b}. The data enable three-dimensional kinematic analyses including analysis of rotation and anisotropy, as well as kinematic analysis of subpopulations \citep{Nitschai2024,Haberle2025, Smith2026}. 

One major application of these kinematic measurements is the search for a central IMBH. Previous studies of $\omega$~Cen have reported both detections and non-detections \citep{Noyola2008,vanderMarel2010,Noyola2010,Baumgardt2017,Baumgardt2019}, with inferred IMBH masses or upper limits of 1-4 $\times 10^4\,M_\odot$, depending sensitively on assumptions regarding the cluster centre, anisotropy, and the contribution of stellar remnants. In \citet{Haberle2024}, the identification of seven fast-moving stars within the central few arcseconds provided new evidence for an intermediate mass black hole. The velocities of these fast stars exceed the escape velocity expected from the stellar mass distribution alone, implying a minimum black hole mass of $\sim8200\,M_\odot$.

Line-of-sight velocities of the stellar velocity field play a central role in constraining the gravitational potential because they can help break degeneracies in orbital models based solely on proper motions. A recent line-of-sight velocity survey using the Very Large Telescope MUSE Narrow Field Mode  did not find any fast stars at the centre of $\omega$~Cen \citep{Pechetti2024}, with the fastest moving stars identified by \citet{Haberle2024} being too faint to be detected in the MUSE catalogue . 

In this work, we use James Webb Space Telescope (JWST)/NIRSpec integral-field unit (IFU) spectroscopy of the core of $\omega$~Cen to obtain new line-of-sight velocity measurements in the crowded central region of the cluster. We extract stellar spectra from IFU data cubes using \texttt{PampelMuse} \citep{Kamann2013, PampelMuse2018} and  measure line-of-sight velocities using synthetic stellar spectra from the PHOENIX library \citep{Phoenix2013} and \texttt{rvspecfit} \citep{rvspecfit2019}. We then combine these measurements with existing proper motion measurements \citep{Haberle2024b} to expand the sample of fast stars in the cluster centre, providing new constraints on the mass and position of the proposed IMBH.

\section{Observations, Data Reduction, and Spectral Extraction}\label{sec:data}

\begin{figure*}
    \centering
    \includegraphics[width=\textwidth]{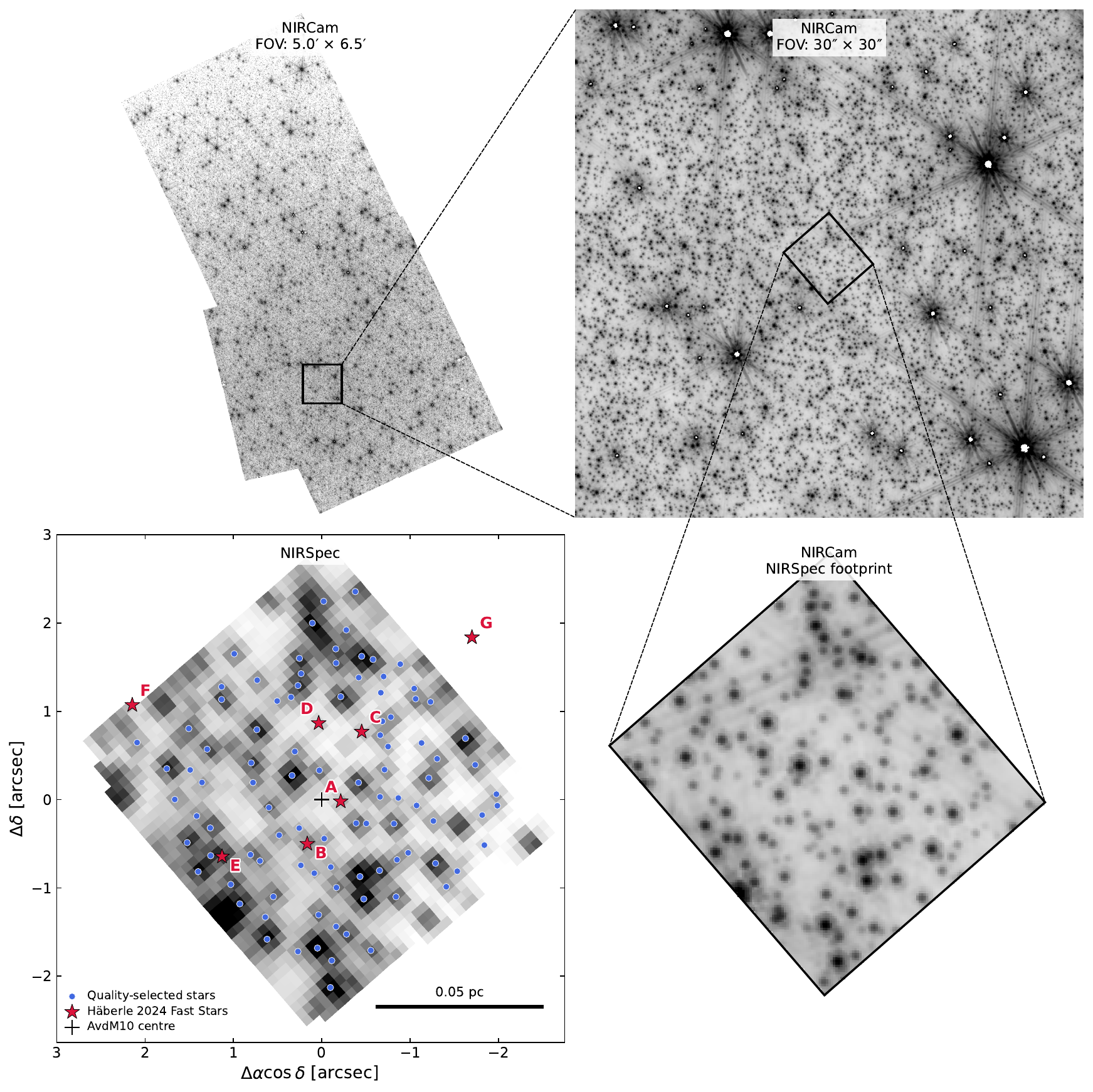}
    \caption{NIRSpec data in context with JWST NIRCam images. The top left panel combines NIRCam images from GO-4344 (PI: Kargaltsev, O.) and GO-8322 (PI: Häberle, M.). The top right and bottom right panels successively zoom into the field of view of the NIRSpec data. The bottom left panel shows the spatial distribution of the 102 quality-selected stars across the collapsed 12-dither JWST/NIRSpec image. Red star markers show the locations of fast stars A--G identified by \citet{Haberle2024} from proper motions alone, corresponding to projected velocities exceeding $62~\mathrm{km~s^{-1}}$. Of these, only stars A--E lie within the NIRSpec field of view and have updated three-dimensional velocities incorporating JWST/NIRSpec line-of-sight velocities; stars F and G fall outside the NIRSpec field of view and are not included in our spectroscopic analysis. Blue circles show all of the quality-selected stars in our analysis, including fast stars A--E. The black cross marks the AvdM10 centre \citep{Anderson2010}, from which the plotted coordinate offsets are measured. The scale bar represents $0.05~\mathrm{pc}$ at the adopted cluster distance of $5.43~\mathrm{kpc}$.}
    \label{fig:flat_cube}
\end{figure*}

\subsection{JWST/NIRSpec IFU Observations}\label{sec:observations}

We observed the central region of $\omega$~Centauri with the NIRSpec integral field unit (IFU) \citep{Jakobsen2022, Boker2022} as part of Cycle 3 GO program 5137 (PI: A. Seth). The observations were obtained on 2025 June 10--11. The NIRSpec IFU aperture covers \(3\arcsec \times 3\arcsec\), corresponding to \(0.077 \times 0.077\)~pc at the adopted distance of 5.43$\pm$0.05~kpc \citep{Baumgardt2021}\footnote{We use the distance of 5.43~kpc here for direct comparison to the results in \citet{Haberle2024b}, however we note the presentation of an updated kinematic distance based on oMEGACat data of 5.49$\pm$0.06~kpc presented in \citet{Haberle2025}.}. The native \(0.1\arcsec \times 0.1\arcsec\) spaxels correspond to \(0.0026 \times 0.0026\)~pc. A 12-point dither pattern was used with the high-resolution (R~$\sim2700$) grating/filter configuration G235H/F170LP, providing spectral coverage from 1.66 to 3.17~$\mu$m. At each dither position, the observations used the NRSIRS2 readout pattern with eight groups per integration and five integrations, for a total on-source exposure time of 35.9 ks. Figure~\ref{fig:flat_cube} shows the NIRSpec field in the context of the JWST/NIRCam imaging used to construct the reference source catalogue, together with a collapsed image of the NIRSpec data.

\subsection{JWST Pipeline Reduction and Cube Construction}\label{sec:pipeline_reduction}


We reduced the data using a developmental version of the JWST Calibration Pipeline (v1.21.0.dev285+g79f688789) with Calibration Reference Data System (CRDS) context \texttt{jwst\_1531.pmap}, which specifies the calibration reference files used during pipeline processing. This pre-release version incorporated the new adaptive trace model step and was otherwise nearly identical to the subsequently released Build 12.3 (\texttt{jwst} 2.0.0).

Detector-level processing was performed with \texttt{calwebb\_detector1}, including saturation correction, superbias subtraction, reference-pixel correction, linearity and dark-current correction, jump detection, ramp fitting, and gain scaling. Spectroscopic calibration was performed with \texttt{calwebb\_spec2}, including WCS assignment, bad-pixel self-calibration, imprint subtraction, wavelength calibration, flat-fielding, pathloss correction, photometric calibration, and pixel replacement. For bad-pixel self-calibration (\texttt{badpix\_selfcal}), we used the science and dedicated background exposures to identify and flag residual bad pixels. Including the background exposures helps prevent persistent source emission in this crowded field from being misidentified as defective pixels. The background exposures were not directly subtracted from the science data.

Final cube construction used \texttt{calwebb\_spec3}, including outlier rejection, pixel replacement, cube building, and adaptive trace modelling \citep{Law2026}. This adaptive trace model significantly mitigates the "wiggles" in the data caused by undersampling of the point spread function that are common when observing compact sources with the NIRSpec IFU \citep{Perna2023,Dumont2025}.  For the adaptive trace model step, we adopted non-default parameters (\texttt{oversample=3}, \texttt{fit\_threshold=0} and \texttt{slope\_limit=0}) to apply trace-model corrections across the full field of view rather than restricting the solution to the brightest sources. We constructed a full NIRSpec IFU cube combining all 12 dither positions for the primary spectral extraction and analysis of line-of-sight velocities. We also constructed three cubes from separate 4-dither subgroups. Subgroup cubes were built from consecutive dithered observations (1--4, 5--8, and 9--12), with each grouping corresponding to a complete 4-point square dither pattern. This grouping preserves the intended NIRSpec IFU spatial sampling strategy, improving reconstruction of the point-spread function (PSF) while mitigating detector defects, bad pixels, and slicer-dependent systematics through complementary spatial coverage across the field of view. Each subgroup shares the same spatial, $(x,y)$ and $(\alpha,\delta)$, coordinates and spectral grid as the full cube by adopting identical cube geometry, spatial sampling, spectral sampling, and wavelength limits. All cubes were constructed in the \texttt{ifualign} coordinate system.

\subsection{Spectral Extraction with \texttt{PampelMuse}}\label{spectral_extraction}

We extracted stellar spectra for 160 stars from the 12-dither NIRSpec IFU cube with \texttt{PampelMuse}, a crowded-field extraction code that models each wavelength plane of an integral-field cube as a superposition of PSF-convolved point sources and sky components. The stellar source positions and relative brightnesses were taken from the JWST/NIRCam photometric catalogue of the central region of $\omega$~Cen obtained as part of program GO-8322 and presented in \citet{Haberle2026}, using the F200W magnitudes as the \texttt{PampelMuse} reference passband. The NIRSpec detector gap produces a wavelength interval with incomplete coverage requiring the stellar spectra to be extracted in two pieces, we label them the NRS1 and NRS2 spectra corresponding to the blue and red side of the chip gap. The NRS1 extraction covers 1.680--2.333~$\mu$m, while the NRS2 extraction covers 2.512--3.165~$\mu$m. 

For each wavelength region, \texttt{PampelMuse} first matched the stars visible in the IFU cube to the stellar source catalogue, determining the transformation between catalogue coordinates and cube spaxel coordinates. It then fit the cube in coarsely binned wavelength layers, where every 50 adjacent spectral layers were combined into a single layer, using a double-Gaussian PSF model to measure the wavelength-dependent PSF and refine the astrometric solution, weighted by the flux uncertainties from the JWST data cubes. The resulting PSF and source-position parameters were smoothed as functions of wavelength using fourth-order polynomial fits.

In a final pass, the cube was refit at the native spectral sampling with the smoothed PSF and astrometric parameters held fixed, solving only for the stellar fluxes in each wavelength layer. Spatially diffuse background flux was modelled simultaneously with the stellar spectra. This process results in 160 pairs (NRS1--NRS2) of stellar spectra. 

In addition to the 12-dither cube, stellar spectra from the three 4-dither subgroup cubes, corresponding to dithers 01--04, 05--08, and 09--12, were then extracted with the same catalogue locations, wavelength regions, PSF functional form, polynomial order, and background treatment. Since the NIRSpec IFU dithering pattern can introduce subpixel shifts and slice-dependent sampling variations that modify the effective cube-reconstructed PSF between dither sets \citep{NIRSpecIFUDithers}, we fit the PSF and astrometric solutions independently for each 4-dither cube.

\section{Methods}\label{sec:methods}

We measured the line-of-sight velocities and their uncertainties for each extracted stellar spectrum using \texttt{rvspecfit} \citep{rvspecfit2011, rvspecfit2019} (Section~\ref{sec:measure_rv}). To identify reliable measurements, we used a weight map based on the overlapping spatial coverage of the 12 dithers and supplemented this selection with visual inspection of both the spectra and their best-fitting models (Section~\ref{sec:final_sample}). We evaluated the velocity uncertainties using two independent approaches: Monte Carlo simulations and comparisons between measurements obtained from independent subcubes (Section~\ref{sec:errors}). The resulting line-of-sight velocities were then corrected for the cluster systemic velocity, $v_{\rm sys}=232.99 \pm 0.06~\mathrm{km\,s^{-1}}$ \citep{Nitschai2023}. Finally, we combined these corrected velocities with proper motions from \citet{Haberle2024b} and the adopted cluster distance of 5.43~kpc to derive three-dimensional stellar velocities in the cluster rest frame (Section~\ref{3d_vel}).

\subsection{Line-of-Sight Velocity Measurements with \texttt{rvspecfit}}\label{sec:measure_rv}

\begin{figure*}
    \centering
    \includegraphics[width=\textwidth]{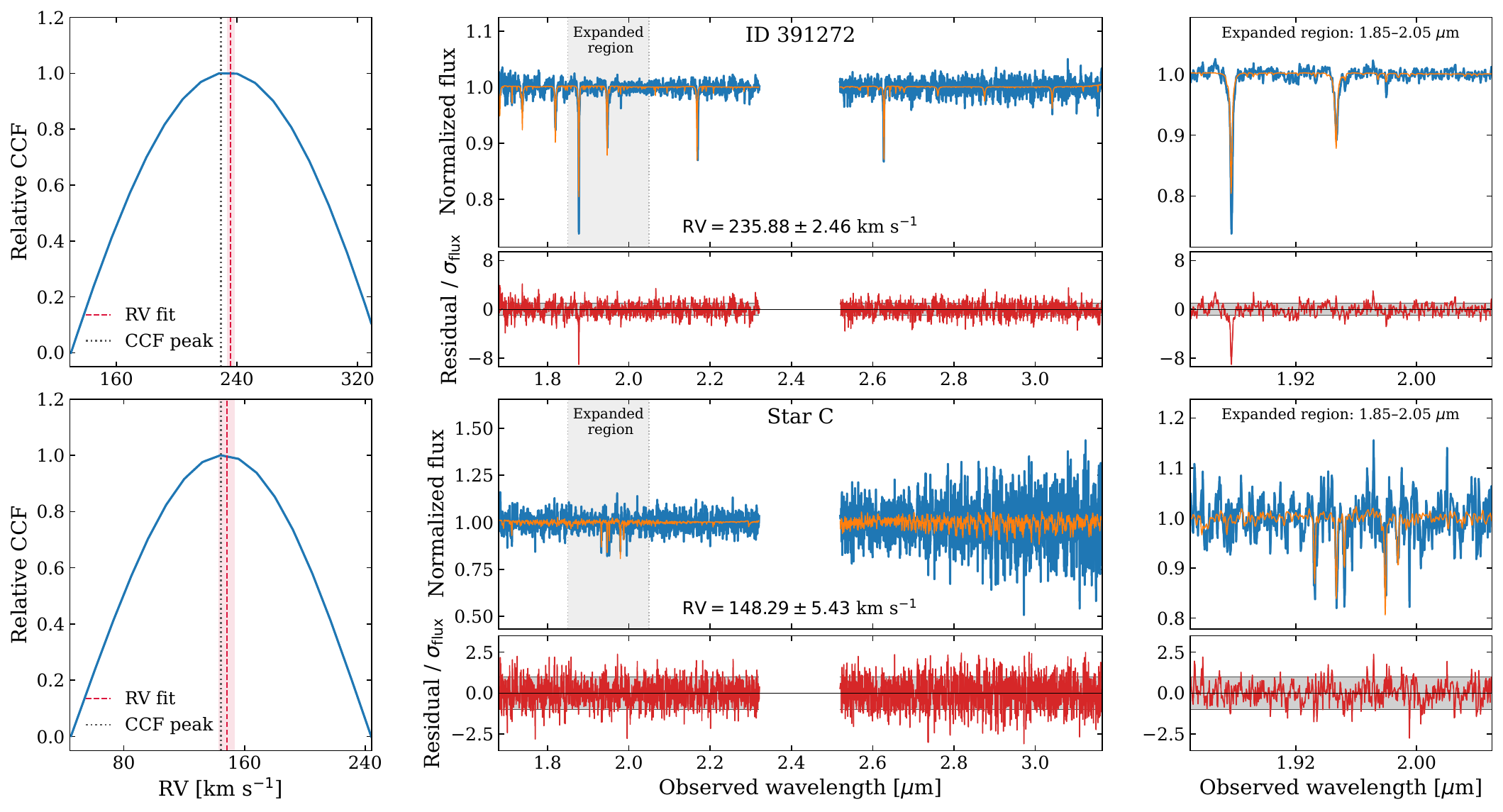}
    \caption{Representative \texttt{rvspecfit} results for a high-S/N spectrum (ID 391272; S/N $\approx$ 90; top) and a low-S/N spectrum (ID 1422379, star C; S/N $\approx$ 12; bottom). Left: Peak regions of the cross correlation functions (CCFs) from the NRS1-arm. The dotted line marks the CCF peak, while the red dashed line and shaded band indicate the fitted RV and its formal uncertainty. Centre: detrended observed spectra (blue) and best-fitting PHOENIX models (orange), with residuals divided by the flux uncertainties shown beneath in red. Right: an enlarged view of the shaded $1.85$--$2.05~\mu\mathrm{m}$ region. Grey lines and filled in regions in the residual panels indicate $\pm1\sigma$ in these normalized units. The fitted RVs and uncertainties are annotated.}
    \label{fig:rv_fits}
\end{figure*}

Line-of-sight velocities were measured with \texttt{rvspecfit}, which determines stellar velocities by fitting observed spectra with interpolated synthetic templates. We constructed the \texttt{rvspecfit} template database from a metal-poor, $\alpha$-enhanced subset of the PHOENIX-ACES-AGSS-COND-2011 library \citep{Phoenix2013}. The adopted library contains 2941 templates spanning $T_{\mathrm{eff}}=3500$--8000~K, $\log g=1.0$--5.0, $[\mathrm{Fe/H}]=-2.0$ to $-0.5$, and $[\alpha/\mathrm{Fe}]=+0.20$ and $+0.40$. To match the NIRSpec observations, the templates were convolved to the instrumental resolution (R~$\sim2700$) and resampled onto an internal logarithmic wavelength grid covering 16500--31800~\AA. The resulting template set formed the basis of the interpolation and cross-correlation databases used for the velocity fits.

Prior to fitting, both the observed spectra and synthetic templates were detrended using a Butterworth filter implemented with \texttt{scipy.signal.butter} \citep{Scipy2020}. This procedure removes large-scale variations in spectral shape, such as gradual slopes and broad bumps, as well as residual wiggles still left after the adaptive trace modelling across the spectrum.  However, this preserves the narrow absorption features used to measure line-of-sight velocities. For each spectrum, we estimated a smooth low-frequency component and divided the flux by this trend, producing a flattened spectrum suitable for cross-correlation and template fitting.

The observed \texttt{PampelMuse} spectra and the PHOENIX templates were detrended separately using filter scales appropriate to their differing spectral characteristics. For the extracted stellar spectra, the continuum trend was estimated using a Butterworth filter with a characteristic scale of 100 spectral pixels, corresponding to approximately 400~\AA. Prior to smoothing, strong spectral features and outlying pixels were masked to reduce their influence on the trend estimate. This relatively short filter scale removes noise-driven broad slopes and residual spectral wiggles while preserving the absorption features used for velocity determination. In contrast, the PHOENIX templates were detrended after convolution to the NIRSpec resolution using a broader 1500-pixel filter scale. Because the templates are sampled at approximately 1~\AA\ per pixel, this corresponds to a smoothing scale of roughly 1500~\AA. Since the synthetic templates are essentially noise-free, the broader filter preserves intrinsic line structure, including extended line wings, while removing only large-scale continuum curvature. These choices suppress low-frequency noise and spectral variations while retaining the line information used to determine line-of-sight velocities.

To prevent the fit from converging on unrealistic stellar parameters while solving for the line-of-sight velocity, we fixed the effective temperature, $T_{\rm eff}$, and surface gravity, $\log g$, of each star to values assigned from its nearest point on a PARSEC isochrone \citep{Bressan2012,Marigo2017} in the F606W--F814W colour--magnitude diagram constructed from the photometric catalogue in \citet{Haberle2024b}. We adopted the same isochrone parameters used for the CMD-based surface-gravity assignments in oMEGACat~I \citep{Nitschai2023}: an age of 13.7~Gyr, $[\mathrm{M/H}]=-0.94$, $A_V=0.23$~mag, and a distance of 5.43~kpc. Although $\omega$~Cen contains multiple stellar populations, the isochrone was used only to provide physically plausible $T_{\rm eff}$ and $\log g$ estimates for template selection rather than to model the cluster's full age--metallicity distribution.

\texttt{rvspecfit} first computed the cross-correlation function (CCF) of the NRS1 spectral segment over a velocity range of $-750$ to $+750~\mathrm{km\,s^{-1}}$ to obtain an initial estimate on line-of-sight velocity. This estimate was then used to initialize a simultaneous maximum-likelihood fit to the NRS1 and NRS2 spectra over 16500--23300~\AA\ and 25200--31800~\AA, respectively. With $T_{\rm eff}$ and $\log g$ fixed to their CMD-derived values, the fit solved only for the line-of-sight velocity by identifying the best-fitting interpolated template spectrum. Following the initial fit, residuals exceeding $3\sigma$ were masked and the fitting procedure was repeated iteratively. 

The formal uncertainty for line-of-sight velocities was taken directly from \texttt{rvspecfit}. The code determines the best-fitting line-of-sight velocity and then estimates the uncertainty from the curvature of the likelihood surface near that solution, using the inverse Hessian matrix. The reported error therefore reflects the statistical precision of the velocity measurement given the spectral features present in the data and the adopted flux uncertainties. We independently assess these formal uncertainties using Monte Carlo realizations and an independent comparison of measurements derived from the three subgroup cubes (Section~\ref{sec:errors}). 

For each star, the fitting procedure returned a best-fitting line-of-sight velocity, its formal uncertainty, and the corresponding model spectra for both wavelength segments. These outputs were used to calculate total and per-arm $\chi^2$ values and to define the quality criteria used in constructing the final line-of-sight kinematic sample (Section~\ref{sec:final_sample}). Representative examples of the fitting results for high- and low-S/N spectra are shown in Figure~\ref{fig:rv_fits}. As a validation of the detrending procedure, we repeated the complete fitting process using the original, non-detrended spectra. After applying the same quality cuts to both sets of measurements, we calculated the differences (detrended minus non-detrended) in line-of-sight velocity, velocity uncertainty, and reduced total $\chi^2$. The median changes in velocity and its uncertainty are both approximately $1\%$ of the median formal velocity uncertainty of $5.77~\mathrm{km\,s^{-1}}$ in the final quality-selected, detrended sample. Thus, detrending improved the fit quality and visual readability of the spectra while producing little systematic change in the derived velocities or their formal uncertainties.

\subsection{Selection of the Final Stellar Sample}\label{sec:final_sample}

Our initial sample comprised 160 stars with spectra extracted in both the NRS1 and NRS2 NIRSpec wavelength ranges. We selected reliable line-of-sight velocity measurements in two stages: a data-coverage cut followed by visual assessment of the spectra and fits.

We evaluated the local data coverage using the WMAP extension of the JWST data cube, a weight map that records the number of detector pixels contributing to each cube voxel. At the spatial pixel corresponding to each star, we calculated the mean WMAP value over the fitted wavelength intervals: 1.65--2.33~$\mu$m in the NRS1 arm and 2.52--3.18~$\mu$m in the NRS2 arm. Inspection of the mean WMAP versus formal uncertainty in the line-of-sight velocities showed a marked increase in uncertainties below a mean WMAP of approximately 25. We therefore required a mean WMAP $>25$, retaining 126 of the 160 extracted stars. For context, the median WMAP value of the retained stars is 171.23, nearly seven times higher than the adopted threshold. Thus, the cut excludes only stars with particularly poor data coverage, as the threshold corresponds to just $\sim15\%$ of the typical coverage in the retained sample.

We then visually inspected the spectra and fits of the remaining stars. We assigned each spectrum a visual quality rank of 1, 2, or 3, retaining ranks 1 and 2 and rejecting rank 3. Rejections were based on ambiguous or inconsistent velocity solutions, poor agreement between the model and observed spectral features, or substantial data-quality issues.  This assessment removed 24 stars, leaving a final sample of 102 stars, all with corresponding proper motions from the astrometric catalogue \citep{Haberle2024b}. 

\begin{figure}
    \centering
    \includegraphics[width=\columnwidth]{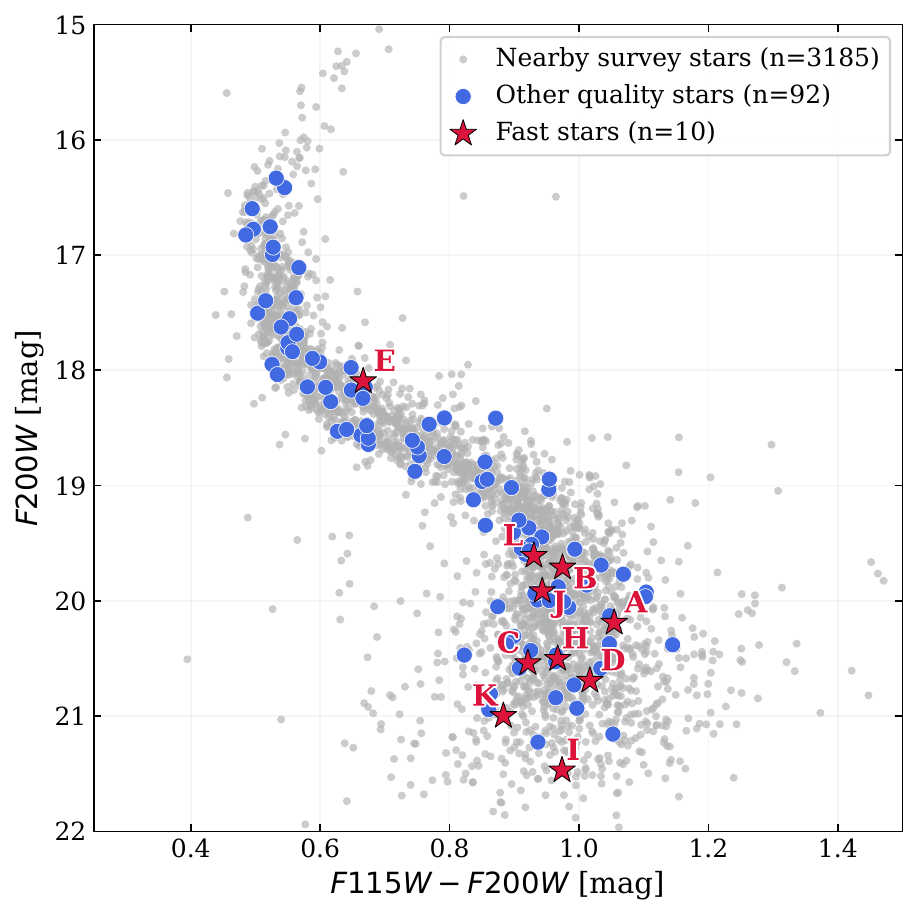}
    \caption{Colour--magnitude diagram showing $F200W$ versus $F115W-F200W$ for 3185 catalogue stars within $10\arcsec$ of the AvdM10 centre (grey), with our 102 quality-selected stars highlighted in blue. Red stars denote stars with nominal three-dimensional velocities exceeding $62~\mathrm{km~s^{-1}}$, including fast stars A--E and fast-star candidates H--L. Photometry is taken from \citet{Haberle2026}. Magnitudes are apparent and have not been corrected for extinction.}
    \label{fig:cmd}
\end{figure}

Figure~\ref{fig:cmd} uses JWST photometry \citep{Haberle2026} and compares the colour--magnitude distribution of our final sample with that of the surrounding cluster within $10\arcsec$ of the adopted centre from \citet{Anderson2010} (which we will hereafter refer to as the AvdM10 centre), showing the range of F200W magnitudes and colours sampled by our line-of-sight velocity measurements.

\subsection{Validation of Line-of-Sight Velocity Uncertainties}\label{sec:errors}

\subsubsection{Monte Carlo Error Propagation}\label{sec:mc_errors}

To assess the formal \texttt{rvspecfit} line-of-sight velocity uncertainties, we generated 100 Monte Carlo realizations for each of the 102 stars in the final sample. Independent Gaussian perturbations, with standard deviations given by the flux-error arrays, were added to the observed spectra before detrending. Each realization was then detrended and fitted using the same wavelength intervals, detrended templates, and preprocessing criteria as the original fit (Section~\ref{sec:measure_rv}). The isochrone-derived $T_{\rm eff}$ and $\log g$ values were held fixed at their fiducial values. Cross-correlation initialization and iterative outlier rejection were repeated for every realization.

For each star, we defined the Monte Carlo RV uncertainty as $\sigma_{\rm MC}=(v_{84}-v_{16})/2$, where $v_{16}$ and $v_{84}$ are the 16th and 84th percentiles of the recovered RV distribution. We compare these Monte Carlo uncertainties with the formal \texttt{rvspecfit} uncertainties from the fiducial 12-dither fits. The median of the per-star ratios $\sigma_{\rm MC}/\sigma_{\rm fid}$ is 0.99, indicating excellent agreement between the Monte Carlo and formal \texttt{rvspecfit} uncertainties. This result suggests that the \texttt{rvspecfit} uncertainty estimates accurately propagate pixel-level flux uncertainties through to the final line-of-sight velocity measurements.

\subsubsection{{4-Dither Subcube Validation}}\label{sec:subcube_errors}

\begin{figure}
    \centering
    \includegraphics[width=\columnwidth]{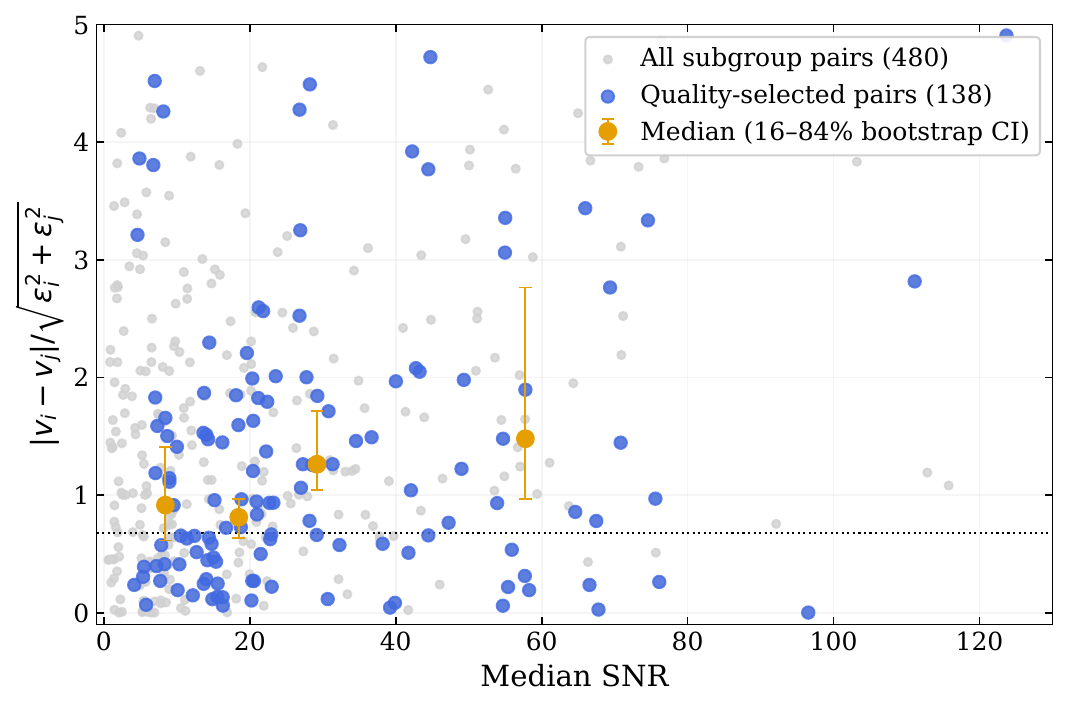}
    \caption{Normalized line-of-sight velocity differences between independent 4-dither subgroup measurements are shown as a function of spectral signal-to-noise ratio. Grey points show all 480 subgroup-pair comparisons, while blue points show 138 comparisons from 46 quality-selected stars. Orange points indicate the median value in four approximately equal-occupancy S/N bins. Error bars show the 16th--84th percentile bootstrap confidence interval on the median. The dotted line marks the expected median value of 0.674 for perfectly estimated Gaussian uncertainties.}
    \label{fig:sub_cube_err}
\end{figure}

We used the three independent 4-dither subgroup cubes (Section~\ref{sec:pipeline_reduction}) to further assess the reliability of the line-of-sight velocity error measurements provided by \texttt{rvspecfit}. Each subgroup cube was processed independently, and stellar spectra were extracted (Section~\ref{spectral_extraction}) and fit using the same spectral-detrending procedure, template library, fixed isochrone-derived $T_{\rm eff}$ and $\log g$ values, and velocity fitting methodology adopted for the full 12-dither cube (Section~\ref{sec:measure_rv}).

The subcube comparison was restricted to stars with reliable measurements in all three subgroup cubes. For each subgroup cube, we collapsed the JWST WMAP extension over the wavelength intervals used for the line-of-sight velocity fits to produce a two-dimensional coverage image. The median value of each collapsed WMAP image was then used as a contour level, defining a high-coverage footprint for that subgroup cube. The resulting contour levels were WMAP$=45$, 53, and 53 for subgroup cubes 1, 2, and 3, respectively. Stars were required to lie within the median-WMAP contour of all three subgroup cubes. This selection preferentially removes stars near the edges of the subgroup footprints, where variations in dither coverage could artificially increase the measured subgroup-to-subgroup scatter. Of the 160 extracted stars, 72 satisfy this coverage requirement. Applying the visual-quality criteria described in Section~\ref{sec:final_sample} reduced this sample to 63 stars. We further required a signal-to-noise ratio of at least 5 in every subgroup fit, yielding 46 stars for the repeatability analysis.

For each selected star, we calculated the three subgroup-pair differences, 1--2, 2--3, and 3--1, yielding 138 pair measurements. We defined the absolute normalized velocity difference as
\begin{equation} 
z = \frac{|v_{{\rm sub},i}-v_{{\rm sub},j}|} {\sqrt{\epsilon_{{\rm sub},i}^{2}+ \epsilon_{{\rm sub},j}^{2}}} 
\label{eq:zscore_subcube} 
\end{equation}
where the denominator is the combined formal uncertainty of the two measurements. Under correctly estimated uncertainties, the quantity defined in Equation~\ref{eq:zscore_subcube} should follow a half-normal distribution with a median value of 0.674.

The 138 quality-selected comparisons were divided into four approximately equal-occupancy S/N bins. Figure~\ref{fig:sub_cube_err} shows the normalized velocity differences as a function of pooled spectral S/N. Orange points indicate the median normalized velocity difference in each S/N bin. The vertical error bars represent the 16th--84th percentile confidence interval on the median. The two lowest-S/N bins have median normalized velocity differences consistent with the value of 0.674 expected for correctly estimated Gaussian uncertainties. The two highest-S/N bins exhibit larger median values, although the broad confidence intervals limit the strength of any inferred trend with S/N. The highest-S/N bin has a median normalized velocity difference of 1.48, with a confidence interval of 0.97--2.76. If interpreted purely as an uncertainty-scaling factor, this corresponds to approximately 2.2 times the expected scatter from the formal errors. However, the excess may reflect a combination of uncertainty underestimation and subgroup-specific systematic effects. 

In absolute terms, the median subgroup velocity differences range from $7.57$ to $12.37~\mathrm{km\,s^{-1}}$ across the four S/N bins, compared with a median formal velocity uncertainty of $5.77~\mathrm{km\,s^{-1}}$ for the quality-selected full-cube measurements. Possible contributors to this larger scatter include spectral-extraction residuals, spatial-coverage variations, wavelength-calibration differences, cube-reconstruction effects, or other systematic differences between subgroup cubes. Such effects may become more apparent as statistical uncertainties decrease. However, the subgroup scatter cannot be transferred directly to the full 12-dither measurements, which use more data and may average over subgroup-specific effects. We therefore regard the subgroup comparison as an empirical robustness test rather than a direct recalibration of the uncertainties adopted for the final full-cube line-of-sight velocities.

\subsubsection{Agreement with MUSE Velocities}\label{sec:muse_comparison} 
\begin{figure} \centering 
\includegraphics[width=\columnwidth]{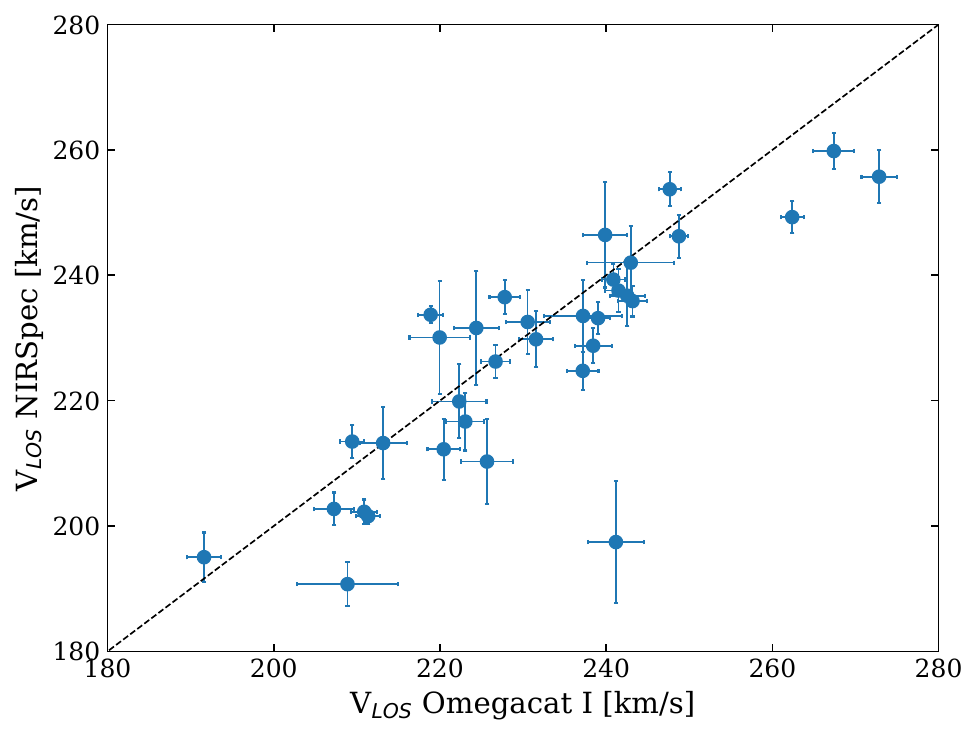} 
\caption{Comparison of NIRSpec and MUSE line-of-sight velocities for 34 quality-selected stars matched by catalogue ID. Error bars show the reported velocity uncertainties, and the dashed line marks one-to-one agreement.} 
\label{fig:muse_comparison} 
\end{figure}

We compared the NIRSpec line-of-sight velocities of our quality-selected stars with the MUSE line-of-sight velocities from OmegaCatI \citep{Nitschai2023}. The catalogues were matched by source ID, and the quality cuts recommended in OmegaCatI were applied, yielding a sample of 34 stars. The comparison is shown in Figure~\ref{fig:muse_comparison}. 

The two datasets show good agreement. The median line-of-sight velocity is \(230.84 \pm 18.17\) km s\(^{-1}\) for NIRSpec and \(231.06 \pm 17.80\) km s\(^{-1}\) for MUSE, where the quoted uncertainties are the sample standard deviations. After accounting for measurement uncertainties, the inferred intrinsic velocity dispersions are also nearly identical, \(18.20^{+2.69}_{-2.19}\) km s\(^{-1}\) for NIRSpec and \(18.12^{+2.58}_{-2.08}\) km s\(^{-1}\) for MUSE. 

On a star-by-star basis, the median velocity difference (NIRSpec minus MUSE) is \(-3.81\) km s\(^{-1}\) with a standard deviation of \(10.49\) km s\(^{-1}\), while the median ratio \(v_{\rm NIRSpec}/v_{\rm MUSE}\) is 0.984. Although individual measurements exhibit some scatter, the close agreement in both the median velocity and intrinsic dispersion indicates that the NIRSpec velocity measurements are consistent with the independent MUSE results. None of the fast stars are among the individual outliers in the sample.  It is possible that significant outliers may result from binary stars; \citet{Wragg2024} found that just 1.4\% of $\omega$~Cen stars have measured velocity variations using the MUSE data.  Examining the archival data and current data, our catalogue of quality-selected stars includes two stars showing large variability consistent with being a binary. These were previously identified by \citet{Saracino2025} (IDs from \citet{Haberle2024b}: 288475, 394296). They tried to characterize the variability with an orbital fit, which did not converge. We also attempted an orbital fit using {\tt periapsis} \citep{Kerr2026} including the newly measured velocity, but still fail to find a converged orbital solution. 

\subsection{Cluster-frame Three-Dimensional Velocities}\label{3d_vel}

To construct three-dimensional stellar velocities, we combined the full-cube line-of-sight velocities with proper motions from \cite{Haberle2024b}. We used the corrected proper-motion components, \texttt{pmra\_corrected} and \texttt{pmdec\_corrected}, and converted them to transverse velocities:
\[
v_{\alpha} = 4.74047\,d\,\mu_{\alpha*},
\qquad
v_{\delta} = 4.74047\,d\,\mu_{\delta},
\]
where $d$ is the adopted distance to $\omega$ Centauri (5.43~kpc), the proper motions are in mas~yr$^{-1}$, and the velocities are in km~s$^{-1}$. The factor 4.74047 converts a proper motion in mas~yr$^{-1}$ at a distance in kpc to a transverse velocity in km~s$^{-1}$. Here, $\mu_{\alpha*}\equiv\mu_{\alpha}\cos\delta$. The total cluster-frame velocity was then calculated by subtracting the systemic line-of-sight velocity of $\omega$ Cen ($232.99 ~\mathrm{km~s^{-1}}$) from the measured line-of-sight velocity and combining it with the two transverse velocity components:
\begin{equation} 
v_{\rm 3D} = \sqrt{ (v_{\rm los}-v_{\rm sys})^2 + v_{\alpha}^2 + v_{\delta}^2 } 
\label{eq:v3d} 
\end{equation}
Uncertainties on $v_{\rm 3D}$ were estimated using Monte Carlo simulations. For each star, the line-of-sight velocity and proper-motion components were repeatedly sampled within their uncertainties and propagated through Equation~\ref{eq:v3d}. The nominal three-dimensional velocity was calculated from the measured quantities, while the 16th and 84th percentiles of the resulting $v_{\rm 3D}$ distribution were adopted as the lower and upper 1$\sigma$ uncertainty bounds, with 2 and 3$\sigma$ limits following a similar procedure.  This approach to quantifying the errors is useful as the 3D velocity distributions can be quite asymmetric, especially in situations where the proper motion error is significantly smaller than the radial velocity.  This situation results in tighter lower limits on the 3D velocity (due to the well established velocity in the proper motion direction) with a longer tail to higher 3D velocities (due to the uncertainty in the radial velocities).  

These cluster-frame 3D velocities provide the primary metric used in this work to identify and characterize candidate high-velocity stars.

\section{Results}\label{sec:results}

\subsection{Final Sample}\label{sec:final_rv_sample}

The final sample comprises 102 stars with line-of-sight velocities measured from the full 12-dither NIRSpec IFU cube (Section~\ref{sec:observations}) that passed the quality-selection criteria described in Section~\ref{sec:final_sample}. All stars have matched proper motions from the \citet{Haberle2024b} catalogue, enabling a combined analysis of their line-of-sight and plane-of-sky velocities. Individual measurements and uncertainties for the fast star candidates are provided in Table~\ref{tab:stellar_velocities}.

\begin{table}
\centering
\caption{Line-of-sight and 3D velocities. ID is the source identifier in the oMEGACat II HST astrometric catalogue \citep{Haberle2024}. RA and Dec values are the ICRS extraction coordinates from \texttt{PampelMuse}. $v_{\rm LOS}$ and $\sigma_{v_{\rm LOS}}$ are the measured line-of-sight velocity and 1$\sigma$ errors; $v_{\rm 3D}$ is the cluster-relative speed, with upper and lower 1$\sigma$ error magnitudes. Just the 10 candidate fast stars are shown here; data for all stars are available online.}
\label{tab:stellar_velocities}
\scriptsize
\setlength{\tabcolsep}{3pt}
\begin{tabular}{lrrrrrrrr}
\hline
Star & ID & RA & Dec & $v_{\rm LOS}$ & $\sigma_{v_{\rm LOS}}$ & $v_{\rm 3D}$ & $\sigma_{\rm 3D,+}$ & $\sigma_{\rm 3D,-}$ \\
 & & (deg) & (deg) & (km s$^{-1}$) & (km s$^{-1}$) & (km s$^{-1}$) & (km s$^{-1}$) & (km s$^{-1}$) \\
\hline
A & 532867 & 201.696745 & -47.479574 & 286.05 & 23.51 & 125.26 & 12.38 & 7.73 \\
B & 475236 & 201.696901 & -47.479708 & 233.10 & 3.32 & 70.75 & 2.39 & 2.11 \\
C & 1422379 & 201.696647 & -47.479355 & 148.29 & 5.43 & 128.65 & 3.71 & 4.15 \\
D & 476492 & 201.696847 & -47.479328 & 190.53 & 10.49 & 87.35 & 5.92 & 4.65 \\
E & 509644 & 201.697297 & -47.479748 & 238.81 & 6.76 & 66.13 & 2.15 & 1.49 \\
H & 509643 & 201.697391 & -47.479515 & 279.92 & 5.89 & 65.29 & 4.73 & 4.24 \\
I & 1438945 & 201.696558 & -47.479233 & 214.70 & 12.15 & 63.27 & 7.15 & 4.81 \\
J & 475234 & 201.697415 & -47.479621 & 197.83 & 5.23 & 62.95 & 3.47 & 3.13 \\
K & 1394577 & 201.696545 & -47.479182 & 319.87 & 9.99 & 95.17 & 9.35 & 8.36 \\
L & 542684 & 201.697517 & -47.479568 & 177.58 & 7.78 & 68.84 & 6.37 & 5.62 \\
... & & & & & & & & \\
\hline
\end{tabular}
\end{table}

\subsection{Line-of-Sight Kinematics, Velocity Dispersion, and Contamination}
\label{sec:fov_kinematics}

The stellar spectra in our quality-selected sample have a median signal-to-noise ratio of $28.2^{+43.2}_{-17.4}$, and the resulting formal line-of-sight velocity uncertainties have a median of $5.8^{+3.2}_{-3.1}~\mathrm{km\,s^{-1}}$, where the quoted uncertainties correspond to the 16th and 84th percentiles of the distribution in both numbers.

After transforming the measured velocities to the cluster rest frame using the adopted systemic velocity of $232.99~\mathrm{km\,s^{-1}}$, we modelled the velocity distribution of the 102 quality-selected stars as an intrinsic Gaussian convolved with the individual measurement uncertainties. This yields a mean line-of-sight velocity of $-3.61^{+2.33}_{-2.34}~\mathrm{km\,s^{-1}}$ and an intrinsic dispersion of $\sigma_{\rm los}=22.70^{+1.88}_{-1.67}~\mathrm{km\,s^{-1}}$, where the quoted uncertainties represent the 16th--84th percentile interval of the MCMC posterior.

To compare the LOS kinematics with the plane-of-sky motions, we converted the proper-motion measurements to velocities at the adopted distance and modelled the resulting RA and DEC velocity distributions in the same manner. The Gaussian-fitted mean velocities are $\mu_{\rm RA}=1.65^{+2.38}_{-2.37}$ and $\mu_{\rm DEC}=-0.60^{+2.41}_{-2.39}~\mathrm{km\,s^{-1}}$, with intrinsic dispersions of $\sigma_{\rm RA}=24.04^{+1.82}_{-1.62}$ and $\sigma_{\rm Dec}=24.29^{+1.84}_{-1.65}~\mathrm{km\,s^{-1}}$. 

The LOS and plane-of-sky dispersions agree within their uncertainties, consistent with the approximately isotropic kinematics reported by \citet{Haberle2025}. Our measured dispersions are somewhat larger than their central $10\arcsec$ proper-motion dispersion of $\sigma_\mu \approx 0.81~\mathrm{mas\,yr^{-1}}$, corresponding to $\sim20.9~\mathrm{km\,s^{-1}}$ at our adopted distance of $5.43~\mathrm{kpc}$. However, our stars lie at substantially smaller projected radii, with a mean distance of $1.39\arcsec$ and a maximum distance of $2.39\arcsec$ from the AvdM10 centre. Given the observed rise in the velocity-dispersion profile towards the cluster centre, a larger dispersion is expected for a sample drawn from these innermost regions \citep{Haberle2025}. We note that \citet{Haberle2025} uses a slightly different distance of $5.494~\mathrm{kpc}$. If we were to instead adopt this distance, all proper-motion-derived velocity dispersions would only increase by $\sim1.1\%$, which is negligible compared to the statistical uncertainties.

$\omega$~Cen's line-of-sight velocity is offset by $>$200~km\,s$^{-1}$ offset from the typical Milky Way foreground \citep[see Fig.~9][]{Nitschai2023}, making our measurements a powerful tool for weeding out potential foreground stars among the existing sample of fast stars. \citet{Haberle2024} found an empirical fast star background at large radii in the cluster that agreed well with Besan\c{c}on model predictions \citep{Robin2003}, with an expected density of fast stars of 0.0025 stars/arcsec$^2$, or just a 2\% chance of a single contaminant in the NIRSpec field of view.  Using the same Besan\c{c}on model (m1612), we find that just 3\% of these expected contaminants have line-of-sight velocities above 148~km\,s$^{-1}$ (the lower limit of all stellar velocities measured) lowering the chance of a single contaminant in the NIRSpec field of view below 0.1\%.  Thus our line-of-sight velocities strongly indicate that all stars we have measured (including the previously detected fast stars) are likely members of $\omega$~Cen.

\begin{figure}
    \centering
    \includegraphics[width=\columnwidth]{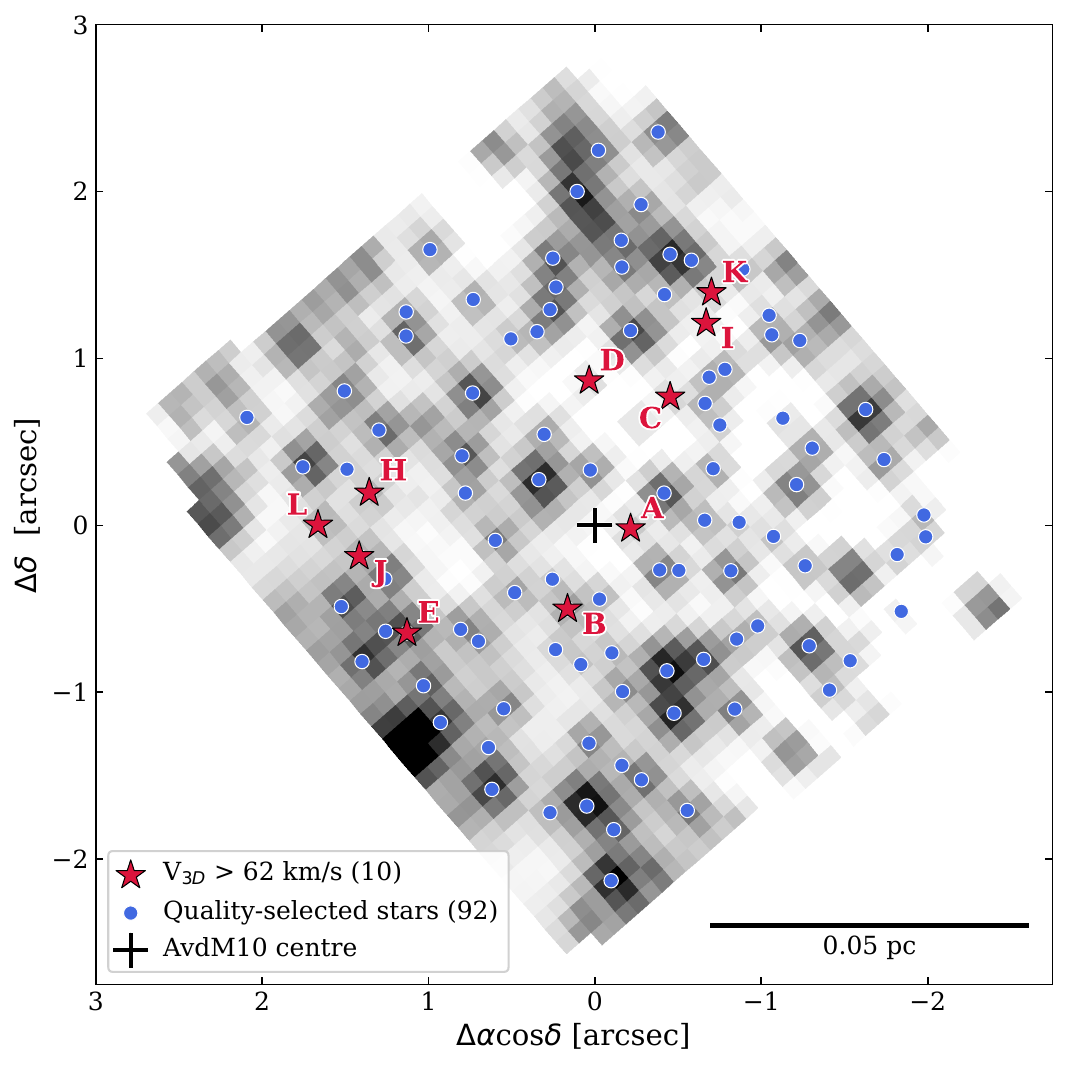}
    \caption{Median-flux map of the full 12-dither NIRSpec IFU cube. The background image shows the median flux in each spaxel, displayed with a logarithmic colour stretch. Blue circles represent our quality selected stars and crimson stars mark the fast star candidates with nominal cluster-frame three-dimensional velocities greater than 62 km s$^{-1}$. The black cross indicates the position of AvdM10.}
    \label{fig:star_map}
\end{figure}

\subsection{New Fast Star Candidates}\label{new_fast_stars}

Ten of the 102 quality-selected stars have cluster-frame speeds $v_{\rm 3D}>62~\mathrm{km\,s^{-1}}$ and lie within $1.67\arcsec$ of the cluster centre (Figure~\ref{fig:star_map}). Five correspond to the previously identified fast stars A--E of \citet{Haberle2024} (their stars F and G lie outside the NIRSpec IFU field of view and are not included in our sample). Five additional stars have nominal three-dimensional speeds above the adopted threshold. We refer to these newly identified objects as fast stars H, I, J, K, and L, ordered by projected distance from AvdM10. Their proper motion velocities alone fall below the fast star threshold, but the inclusion of our line-of-sight velocities increases their total three-dimensional speeds above $62~\mathrm{km\,s^{-1}}$. Spectra and best-fitting spectral models for all ten fast-star candidates are presented in Appendix~\ref{sec:appendix}.

Figure~\ref{fig:star_map} shows the spatial distribution of the fast star candidates and the full quality-selected sample on top of the flattened NIRSpec data cube. The newly identified fast star candidates occupy projected radii similar to those of the previously identified fast stars. 

The fast-star candidates also appear preferentially associated with the faint end of the stellar population. Figure~\ref{fig:cmd} illustrates this tendency, showing their locations relative to the full stellar sample in the $m_{\rm F200W}$ versus $(m_{\rm F115W}-m_{\rm F200W})$ colour--magnitude diagram. A similar tendency was reported by \citet{Haberle2024}, who noted that the four fastest-moving stars nearest the centre of $\omega$ Cen were all relatively faint ($m_{\rm F606W} > 22.7$). Given the magnitude distribution of stars in the cluster centre, the probability of finding four such faint stars by chance is only $P = 0.013$. Extending this analysis to the full sample of 10 fast star candidates identified here, we compared their magnitude distribution to that of all other survey sources within $10^{\arcsec}$ of $\omega$~Cen using Anderson--Darling two-sample tests. In the F200W filter, the fast-star sample ($N = 10$) was compared to 3,180 non-fast sources, yielding an Anderson--Darling statistic of 2.755 and a $p$-value of 0.024. In the F115W filter, the comparison between 10 fast stars and 3,175 non-fast sources gave an Anderson--Darling statistic of 2.695 and a $p$-value of 0.026. In both filters, the null hypothesis that the fast and non-fast stars are drawn from the same magnitude distribution is rejected at the 5\% significance level. These results provide further evidence that the fast-star candidates are preferentially associated with the fainter end of the stellar population.

\begin{figure*}
    \centering
    \includegraphics[width=\textwidth]{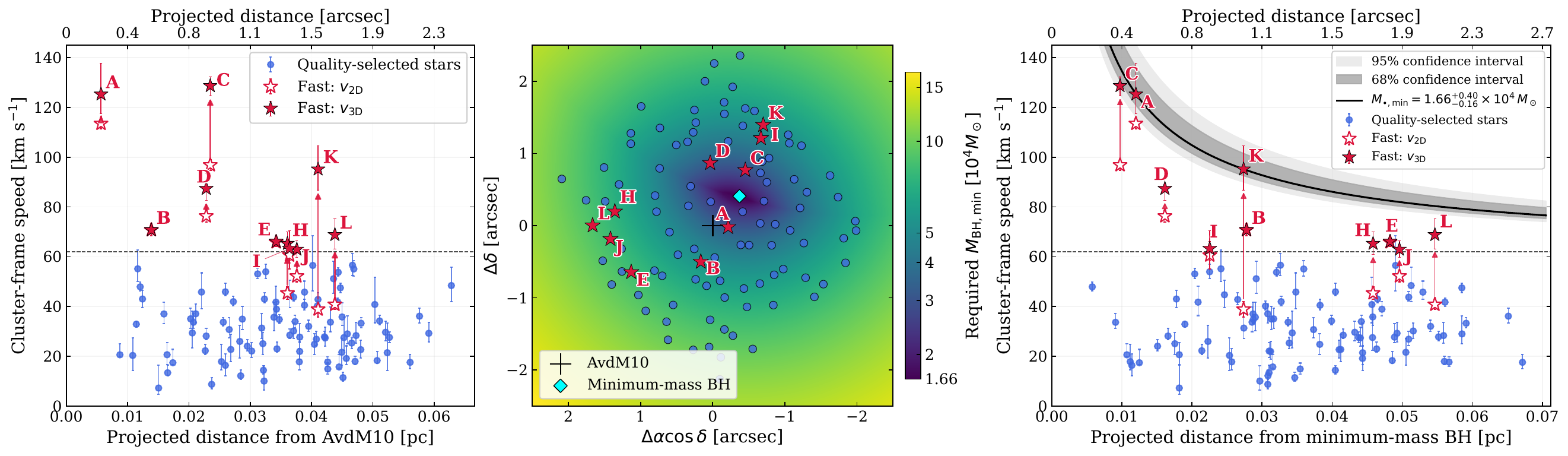}
    \caption{Three-dimensional stellar kinematics and the minimum IMBH mass required to bind the fast-star candidates. Left: cluster-frame 3D speeds versus projected distance from the AvdM10 centre. Blue circles show quality-selected stars below the adopted escape velocity of $62~\mathrm{km\,s^{-1}}$ (dashed line). Filled red stars show the 3D speeds of the ten fast-star candidates, labelled A--E and H--L (new fast stars candidates, H--L, are labelled in increasing projected radius); connected open stars show their 2D proper motion speeds. Centre: minimum IMBH mass required to bind all ten candidates at each trial position, including the cluster potential. The plus marks the AvdM10 centre, and the cyan diamond marks the position permitting the lowest mass: $(\alpha,\delta)=(201.696680^\circ,-47.479456^\circ)$, corresponding to $(\Delta\alpha\cos\delta,\Delta\delta)=(-0.372,+0.408)\arcsec$ relative to AvdM10. Right: cluster-frame 3D speeds versus projected distance from this position, with the combined cluster-plus-IMBH escape-speed curve shown in black. }
    \label{fig:minmass}
\end{figure*}

Figure~\ref{fig:minmass} shows the three-dimensional and tangential speeds of the fast stars as a function of projected distance from the AvdM10 centre (left), their positions overlaid on the minimum IMBH mass required to bind them (centre), and their three-dimensional speeds relative to the preferred minimum-mass IMBH position (right). The fastest stars in three dimensions are stars A and C, with $v_{\rm 3D}=125.3^{+12.4}_{-7.7}$ and $128.7^{+3.7}_{-4.2}~\mathrm{km\,s^{-1}}$ at projected radii of $0.22\arcsec$ and $0.89\arcsec$, respectively.  
The two stars with the largest absolute cluster-frame line-of-sight velocities are star C ($v_{\rm LOS}=-84.0\pm5.4~\mathrm{km\,s^{-1}}$) and star K ($v_{\rm LOS}=86.9\pm10.0~\mathrm{km\,s^{-1}}$). 

Because several of the stars have three-dimensional velocities close to the adopted threshold, the membership of the fast-star sample depends on how velocity uncertainties are treated. Using the nominal three-dimensional velocities, all ten stars (A--E and H--L) exceed the fast-star threshold. Requiring the lower $1\sigma$ velocity bound to remain above the threshold excludes H, I, and J, reducing the sample to seven stars. Applying the same requirement at the $2\sigma$ level further excludes star L, leaving six stars, while the $3\sigma$ criterion additionally excludes star E, leaving five stars (A--D and K). We use these nested samples in Section~\ref{new_constraints} to assess the sensitivity of the inferred IMBH constraints to the adopted fast-star selection.

We caution that these new fast stars rely on single-epoch line-of-sight velocity measurements, while the initial sample of fast stars in \citet{Haberle2024} were determined using proper motions from hundreds of epochs.  The chance for an outlier measurement or velocity from a tight binary could contribute to these stars' high velocities. We therefore regard these stars as less robust detections relative to the initial proper motion fast stars.  None the less they provide us with new and useful constraints on the IMBH.

\subsection{IMBH Constraints and Robustness}\label{new_constraints}

\subsubsection{Minimum Mass Constraint}
We used the fast stars to derive a lower limit on the mass of a central IMBH and to identify the projected location that permits the lowest such mass. Following \citet{Haberle2024}, we used an escape-velocity argument that accounts for the gravitational potential of both the IMBH and the cluster. 

For an isolated IMBH of mass \(M_{\bullet}\), the escape speed at separation \(r\) is
\begin{equation}
v_{\rm esc}
=
\left(\frac{2GM_{\bullet}}{r}\right)^{1/2}.
\end{equation}
Requiring a star with three-dimensional speed \(v_{\rm 3D}\) to remain bound therefore implies
\begin{equation}
M_{\bullet}
\geq
\frac{r}{2G}v_{\rm 3D}^{2}.
\end{equation}

The cluster potential also contributes to binding the stars, reducing the required IMBH mass. We adopt a cluster-only escape speed of \(v_{\rm esc,cluster}=62~{\rm km\,s^{-1}}\)  \citep{Baumgardt2018, Haberle2024}, at our adopted distance, and approximate it as constant across the small central region occupied by the fast stars. Including this contribution gives the individual lower mass limit
\begin{equation}
M_{\bullet,\min}
=
\frac{r}{2G}
\left(
v_{\rm 3D}^{2}-v_{\rm esc,cluster}^{2}
\right).
\end{equation}

The intrinsic three-dimensional separation \(r\) between each star and a trial IMBH position is unknown because the line-of-sight separation is unconstrained. We therefore evaluate this expression using the projected two-dimensional separation \(R\) in place of \(r\). Since \(R \leq r\), the resulting mass gives a lower limit on the IMBH mass, assuming the star is bound to the combined cluster and IMBH potential.

We evaluated this lower mass limit over a grid of possible IMBH positions near the cluster centre. At each trial black-hole position, we evaluated the projected lower limit for each star using its separation $R_i$. The mass required at that position is set by the most restrictive individual limit. We then searched for the position minimizing this combined constraint. The initial search used a $1001\times1001$ grid centred on the adopted AvdM10 position, $(\alpha,\delta)=(201.696833^\circ,-47.479569^\circ)$. The grid covered $6\arcsec\times6\arcsec$, extending $\pm3\arcsec$ from the centre, with an on-sky spacing of $0.006\arcsec$ in both directions. The RA coordinate range included the $\cos\delta$ correction to ensure a square footprint on the sky. Projected separations were converted to physical distances using $D=5.43~{\rm kpc}$.

For the ten-star sample, we find a lower mass limit of
\begin{equation}
    M_{\bullet,\min}
    =
    1.66^{+0.40}_{-0.16}
    \times10^4~M_\odot.
\end{equation}

For the measured velocities, the minimum occurs at $\alpha=201.696680^{\circ}$ and $\delta=-47.479456^{\circ}$, approximately \(0.55\arcsec\), or \(0.015~{\rm pc}\), N--W from the AvdM10 centre, as shown in the centre panel of Figure~\ref{fig:minmass}. The right panel shows the fast-star velocities and the combined cluster-plus-IMBH escape-speed profile for this solution. The line-of-sight velocity measurements and new fast stars effectively double the minimum mass estimate of 8200$M_\odot$ from \citet{Haberle2024} calculated in the same way; they also move the centre a bit further from star A towards star C due to star C's large line-of-sight velocity.

We estimated the uncertainties on this minimum mass using 1,000 Monte Carlo realizations. In each realization, we independently drew the three velocity components of each star from Gaussian distributions defined by their measured values and uncertainties, recomputed the three-dimensional speeds, and re-optimized the projected IMBH position. The quoted errors span the 16th--84th percentiles of the resulting minimum-mass distribution, relative to the nominal value. They describe uncertainty in the lower mass limit, rather than a measurement of the IMBH mass.

\subsubsection{Sensitivity to Fast-Star Selection}

To assess the sensitivity of the inferred IMBH constraint to the adopted fast-star selection, we repeated the minimum-mass analysis using the nested fast-star samples defined in Section~\ref{new_fast_stars}: the nominal ten-star sample and the corresponding $1\sigma$ (N=7), $2\sigma$ (N=6), and $3\sigma$ (N=5) subsamples. The full minimum-mass calculation was repeated for each sample using the measured stellar velocities and projected positions.

The inferred minimum black-hole mass remains unchanged across all significance-selected samples. This result indicates that the derived lower limit is not driven by a small number of marginal fast-star candidates and is robust to the specific significance threshold adopted. The stars providing the strongest constraints on the minimum black-hole mass are stars A, C, and K which remain present in all considered samples, resulting in a stable IMBH constraint despite changes in sample membership.

We also evaluated the sensitivity of our results to the treatment of the proper motions. The fast-star analysis of \citet{Haberle2024} used the uncorrected proper motions and uncertainties rescaled according to the reduced-$\chi^2$ values of the astrometric fits, whereas our analysis adopts the corrected proper motions presented in \citet{Haberle2024b}. Because the significance with which a star exceeds the $62~\mathrm{km\,s^{-1}}$ threshold depends on the adopted proper-motion uncertainties, the membership of the $1\sigma$, $2\sigma$, and $3\sigma$ fast-star samples changes slightly between the two approaches.

Despite these differences in fast-star membership, the resulting minimum black-hole masses remain statistically consistent. At all significance thresholds, the masses inferred using the corrected and uncorrected proper motions agree within their quoted $1\sigma$ uncertainties.

\subsubsection{Distance Dependence}

The adopted distance of $5.43~{\rm kpc}$ affects the minimum-mass estimate through the conversion of projected angular separations to physical radii, proper motions to tangential velocities, and the inferred cluster escape speed. The minimum mass scales approximately as $M_{\bullet,\min}\propto D^{3}$. Adopting the kinematic distance of $5.494\pm0.061~{\rm kpc}$ instead of $5.43~{\rm kpc}$ would increase the inferred lower mass limit by at most $\sim4\%$ (approximately $600\,M_\odot$ for our nominal value), substantially smaller than the uncertainty arising from the stellar velocity measurements.

\section{Conclusion}\label{sec:conclusion}

We measured line-of-sight velocities for 102 stars within the central $\sim2.5\arcsec$ of $\omega$~Centauri. The sample has a mean cluster-frame line-of-sight velocity of $-3.61^{+2.33}_{-2.34}~\mathrm{km\,s^{-1}}$ and a velocity dispersion of $\sigma_{\rm los}=22.70^{+1.88}_{-1.67}~\mathrm{km\,s^{-1}}$. The line-of-sight velocities also provide confirmation that five of the fast stars identified using proper motions by \citet{Haberle2024} are cluster members.  By combining the line-of-sight velocities with proper-motion measurements, we expanded the sample of fast-moving stars in the cluster core. Within the NIRSpec field of view, we identified ten stars with cluster-frame three-dimensional velocities exceeding the cluster-only escape velocity of $62~\mathrm{km\,s^{-1}}$. In addition to the five stars previously identified from their proper motions alone \citep{Haberle2024}, we found five additional candidates to exceed the escape-velocity threshold when their line-of-sight velocities were included. Using this ten-star sample, we derived a lower limit on the mass of a central IMBH of \[ M_{\bullet,\min} = 1.66^{+0.40}_{-0.16}\times10^{4}\,M_{\odot}. \] The projected IMBH position that minimizes this mass constraint is located at $\alpha=201.696680^{\circ}$ and $\delta=-47.479456^{\circ}$, approximately $0.55\arcsec$ ($0.015~\mathrm{pc}$) N--W of the AvdM10 centre.
Including the line-of-sight velocities raises the lower mass limit to approximately twice the $8200\,M_\odot$ inferred by \citet{Haberle2024} from proper motions alone. This increase highlights the importance of full three-dimensional kinematic measurements in constraining the central mass distribution of $\omega$~Centauri.

\section*{Acknowledgements}
This work is based [in part] on observations made with the NASA/ESA/CSA James Webb Space Telescope. The data were obtained from the Mikulski Archive for Space Telescopes at the Space Telescope Science Institute, which is operated by the Association of Universities for Research in Astronomy, Inc., under NASA contract NAS5-03127 for JWST. These observations are associated with program \#5137.

K.G. and A.S. were supported by James Webb Space Telescope general observer grant JWST-GO-05137. SK gratefully acknowledges funding from UKRI through a Future Leaders Fellowship (grant no. MR/Y034147/1). A.F.K. acknowledges funding from the Austrian Science Fund (FWF) [grant DOI 10.55776/ESP542].

\section*{Data Availability}

The data used in this work are publicly available from the Mikulski Archive for Space Telescopes (MAST). The specific observations analysed in this work can be accessed through the MAST dataset DOI: https://doi.org/10.17909/x4cn-6q02. Reduced data products are available from the corresponding author upon reasonable request.




\begin{thebibliography}{}
\makeatletter
\relax
\def\mn@urlcharsother{\let\do\@makeother \do\$\do\&\do\#\do\^\do\_\do\%\do\~}
\def\mn@doi{\begingroup\mn@urlcharsother \@ifnextchar [ {\mn@doi@} {\mn@doi@[]}}
\def\mn@doi@[#1]#2{\def\@tempa{#1}\ifx\@tempa\@empty \href {http://dx.doi.org/#2} {doi:#2}\else \href {http://dx.doi.org/#2} {#1}\fi \endgroup}
\def\mn@eprint#1#2{\mn@eprint@#1:#2::\@nil}
\def\mn@eprint@arXiv#1{\href {http://arxiv.org/abs/#1} {{\tt arXiv:#1}}}
\def\mn@eprint@dblp#1{\href {http://dblp.uni-trier.de/rec/bibtex/#1.xml} {dblp:#1}}
\def\mn@eprint@#1:#2:#3:#4\@nil{\def\@tempa {#1}\def\@tempb {#2}\def\@tempc {#3}\ifx \@tempc \@empty \let \@tempc \@tempb \let \@tempb \@tempa \fi \ifx \@tempb \@empty \def\@tempb {arXiv}\fi \@ifundefined {mn@eprint@\@tempb}{\@tempb:\@tempc}{\expandafter \expandafter \csname mn@eprint@\@tempb\endcsname \expandafter{\@tempc}}}

\bibitem[\protect\citeauthoryear{{Anderson} \& {van der Marel}}{{Anderson} \& {van der Marel}}{2010}]{Anderson2010}
{Anderson} J.,  {van der Marel} R.~P.,  2010, \mn@doi [\apj] {10.1088/0004-637X/710/2/1032}, \href {https://ui.adsabs.harvard.edu/abs/2010ApJ...710.1032A} {710, 1032}

\bibitem[\protect\citeauthoryear{{Baumgardt}}{{Baumgardt}}{2017}]{Baumgardt2017}
{Baumgardt} H.,  2017, \mn@doi [\mnras] {10.1093/mnras/stw2488}, \href {https://ui.adsabs.harvard.edu/abs/2017MNRAS.464.2174B} {464, 2174}

\bibitem[\protect\citeauthoryear{{Baumgardt} \& {Hilker}}{{Baumgardt} \& {Hilker}}{2018}]{Baumgardt2018}
{Baumgardt} H.,  {Hilker} M.,  2018, \mn@doi [\mnras] {10.1093/mnras/sty1057}, \href {https://ui.adsabs.harvard.edu/abs/2018MNRAS.478.1520B} {478, 1520}

\bibitem[\protect\citeauthoryear{{Baumgardt} \& {Vasiliev}}{{Baumgardt} \& {Vasiliev}}{2021}]{Baumgardt2021}
{Baumgardt} H.,  {Vasiliev} E.,  2021, \mn@doi [\mnras] {10.1093/mnras/stab1474}, \href {https://ui.adsabs.harvard.edu/abs/2021MNRAS.505.5957B} {505, 5957}

\bibitem[\protect\citeauthoryear{{Baumgardt} et~al.,}{{Baumgardt} et~al.}{2019}]{Baumgardt2019}
{Baumgardt} H.,  et~al., 2019, \mn@doi [\mnras] {10.1093/mnras/stz2060}, \href {https://ui.adsabs.harvard.edu/abs/2019MNRAS.488.5340B} {488, 5340}

\bibitem[\protect\citeauthoryear{{Bellini}, {Milone}, {Anderson}, {Marino}, {Piotto}, {van der Marel}, {Bedin}  \& {King}}{{Bellini} et~al.}{2017}]{Bellini2017}
{Bellini} A.,  {Milone} A.~P.,  {Anderson} J.,  {Marino} A.~F.,  {Piotto} G.,  {van der Marel} R.~P.,  {Bedin} L.~R.,   {King} I.~R.,  2017, \mn@doi [\apj] {10.3847/1538-4357/aa7b7e}, \href {https://scixplorer.org/abs/2017ApJ...844..164B} {844, 164}

\bibitem[\protect\citeauthoryear{{B{\"o}ker} et~al.,}{{B{\"o}ker} et~al.}{2022}]{Boker2022}
{B{\"o}ker} T.,  et~al., 2022, \mn@doi [\aap] {10.1051/0004-6361/202142589}, \href {https://scixplorer.org/abs/2022A&A...661A..82B} {661, A82}

\bibitem[\protect\citeauthoryear{{Bressan}, {Marigo}, {Girardi}, {Salasnich}, {Dal Cero}, {Rubele}  \& {Nanni}}{{Bressan} et~al.}{2012}]{Bressan2012}
{Bressan} A.,  {Marigo} P.,  {Girardi} L.,  {Salasnich} B.,  {Dal Cero} C.,  {Rubele} S.,   {Nanni} A.,  2012, \mn@doi [\mnras] {10.1111/j.1365-2966.2012.21948.x}, \href {https://ui.adsabs.harvard.edu/abs/2012MNRAS.427..127B} {427, 127}

\bibitem[\protect\citeauthoryear{{Clontz} et~al.,}{{Clontz} et~al.}{2024}]{Clontz2024}
{Clontz} C.,  et~al., 2024, \mn@doi [\apj] {10.3847/1538-4357/ad8621}, \href {https://ui.adsabs.harvard.edu/abs/2024ApJ...977...14C} {977, 14}

\bibitem[\protect\citeauthoryear{{Clontz} et~al.,}{{Clontz} et~al.}{2026}]{Clontz2026}
{Clontz} C.,  et~al., 2026, \mn@doi [\apj] {10.3847/1538-4357/ae3756}, \href {https://ui.adsabs.harvard.edu/abs/2026ApJ...998..177C} {998, 177}

\bibitem[\protect\citeauthoryear{{Dumont} et~al.,}{{Dumont} et~al.}{2025}]{Dumont2025}
{Dumont} A.,  et~al., 2025, \mn@doi [\aap] {10.1051/0004-6361/202554494}, \href {https://scixplorer.org/abs/2025A&A...703A..54D} {703, A54}

\bibitem[\protect\citeauthoryear{{Greene}, {Strader}  \& {Ho}}{{Greene} et~al.}{2020}]{Greene2020}
{Greene} J.~E.,  {Strader} J.,   {Ho} L.~C.,  2020, \mn@doi [\araa] {10.1146/annurev-astro-032620-021835}, \href {https://ui.adsabs.harvard.edu/abs/2020ARA&A..58..257G} {58, 257}

\bibitem[\protect\citeauthoryear{{H{\"a}berle} et~al.,}{{H{\"a}berle} et~al.}{2024a}]{Haberle2024}
{H{\"a}berle} M.,  et~al., 2024a, \mn@doi [\nat] {10.1038/s41586-024-07511-z}, \href {https://ui.adsabs.harvard.edu/abs/2024Natur.631..285H} {631, 285}

\bibitem[\protect\citeauthoryear{{H{\"a}berle} et~al.,}{{H{\"a}berle} et~al.}{2024b}]{Haberle2024b}
{H{\"a}berle} M.,  et~al., 2024b, \mn@doi [\apj] {10.3847/1538-4357/ad47f5}, \href {https://ui.adsabs.harvard.edu/abs/2024ApJ...970..192H} {970, 192}

\bibitem[\protect\citeauthoryear{{H{\"a}berle} et~al.,}{{H{\"a}berle} et~al.}{2025}]{Haberle2025}
{H{\"a}berle} M.,  et~al., 2025, \mn@doi [\apj] {10.3847/1538-4357/adbe67}, \href {https://ui.adsabs.harvard.edu/abs/2025ApJ...983...95H} {983, 95}

\bibitem[\protect\citeauthoryear{{H{\"a}berle} et~al.,}{{H{\"a}berle} et~al.}{2026}]{Haberle2026}
{H{\"a}berle} M.,  et~al., 2026, \mn@doi [arXiv e-prints] {10.48550/arXiv.2611.23150}, \href {https://scixplorer.org/abs/2026arXiv261123150H} {p. arXiv:2611.23150}

\bibitem[\protect\citeauthoryear{{Husser}, {Wende-von Berg}, {Dreizler}, {Homeier}, {Reiners}, {Barman}  \& {Hauschildt}}{{Husser} et~al.}{2013}]{Phoenix2013}
{Husser} T.-O.,  {Wende-von Berg} S.,  {Dreizler} S.,  {Homeier} D.,  {Reiners} A.,  {Barman} T.,   {Hauschildt} P.~H.,  2013, \mn@doi [\aap] {10.1051/0004-6361/201219058}, \href {https://ui.adsabs.harvard.edu/abs/2013A&A...553A...6H} {553, A6}

\bibitem[\protect\citeauthoryear{{Jakobsen} et~al.,}{{Jakobsen} et~al.}{2022}]{Jakobsen2022}
{Jakobsen} P.,  et~al., 2022, \mn@doi [\aap] {10.1051/0004-6361/202142663}, \href {https://scixplorer.org/abs/2022A&A...661A..80J} {661, A80}

\bibitem[\protect\citeauthoryear{{Johnson} \& {Pilachowski}}{{Johnson} \& {Pilachowski}}{2010}]{Johnson2010}
{Johnson} C.~I.,  {Pilachowski} C.~A.,  2010, \mn@doi [\apj] {10.1088/0004-637X/722/2/1373}, \href {https://scixplorer.org/abs/2010ApJ...722.1373J} {722, 1373}

\bibitem[\protect\citeauthoryear{{Kamann}}{{Kamann}}{2018}]{PampelMuse2018}
{Kamann} S.,  2018, {PampelMuse: Crowded-field 3D spectroscopy}, Astrophysics Source Code Library, record ascl:1805.021 (\mn@eprint {ascl} {1805.021})

\bibitem[\protect\citeauthoryear{{Kamann}, {Wisotzki}  \& {Roth}}{{Kamann} et~al.}{2013}]{Kamann2013}
{Kamann} S.,  {Wisotzki} L.,   {Roth} M.~M.,  2013, \mn@doi [\aap] {10.1051/0004-6361/201220476}, \href {https://scixplorer.org/abs/2013A&A...549A..71K} {549, A71}

\bibitem[\protect\citeauthoryear{{Kerr}, {Whitaker}, {Seth}, {Strader}, {H{\"a}berle}  \& {Kamann}}{{Kerr} et~al.}{2026}]{Kerr2026}
{Kerr} E.,  {Whitaker} M.,  {Seth} A.,  {Strader} J.,  {H{\"a}berle} M.,   {Kamann} S.,  2026, \mn@doi [arXiv e-prints] {10.48550/arXiv.2611.34753}, \href {https://scixplorer.org/abs/2026arXiv261134753K} {p. arXiv:2611.34753}

\bibitem[\protect\citeauthoryear{{Koposov}}{{Koposov}}{2019}]{rvspecfit2019}
{Koposov} S.~E.,  2019, {RVSpecFit: Radial velocity and stellar atmospheric parameter fitting}, Astrophysics Source Code Library, record ascl:1907.013 (\mn@eprint {ascl} {1907.013})

\bibitem[\protect\citeauthoryear{{Koposov} et~al.,}{{Koposov} et~al.}{2011}]{rvspecfit2011}
{Koposov} S.~E.,  et~al., 2011, \mn@doi [\apj] {10.1088/0004-637X/736/2/146}, \href {https://ui.adsabs.harvard.edu/abs/2011ApJ...736..146K} {736, 146}

\bibitem[\protect\citeauthoryear{{Law} \& {Clarke}}{{Law} \& {Clarke}}{2026}]{Law2026}
{Law} D.~R.,  {Clarke} M.,  2026, \mn@doi [\aj] {10.3847/1538-3881/ae589a}, \href {https://ui.adsabs.harvard.edu/abs/2026AJ....171..304L} {171, 304}

\bibitem[\protect\citeauthoryear{{Limberg}, {Souza}, {P{\'e}rez-Villegas}, {Rossi}, {Perottoni}  \& {Santucci}}{{Limberg} et~al.}{2022}]{Limberg2022}
{Limberg} G.,  {Souza} S.~O.,  {P{\'e}rez-Villegas} A.,  {Rossi} S.,  {Perottoni} H.~D.,   {Santucci} R.~M.,  2022, \mn@doi [\apj] {10.3847/1538-4357/ac8159}, \href {https://ui.adsabs.harvard.edu/abs/2022ApJ...935..109L} {935, 109}

\bibitem[\protect\citeauthoryear{{Marigo} et~al.,}{{Marigo} et~al.}{2017}]{Marigo2017}
{Marigo} P.,  et~al., 2017, \mn@doi [\apj] {10.3847/1538-4357/835/1/77}, \href {https://ui.adsabs.harvard.edu/abs/2017ApJ...835...77M} {835, 77}

\bibitem[\protect\citeauthoryear{{Merritt}, {Meylan}  \& {Mayor}}{{Merritt} et~al.}{1997}]{Merritt1997}
{Merritt} D.,  {Meylan} G.,   {Mayor} M.,  1997, \mn@doi [\aj] {10.1086/118538}, \href {https://ui.adsabs.harvard.edu/abs/1997AJ....114.1074M} {114, 1074}

\bibitem[\protect\citeauthoryear{{Meylan} \& {Mayor}}{{Meylan} \& {Mayor}}{1986}]{Meylan1986}
{Meylan} G.,  {Mayor} M.,  1986, \aap, \href {https://ui.adsabs.harvard.edu/abs/1986A&A...166..122M} {166, 122}

\bibitem[\protect\citeauthoryear{{Nitschai} et~al.,}{{Nitschai} et~al.}{2023}]{Nitschai2023}
{Nitschai} M.~S.,  et~al., 2023, \mn@doi [\apj] {10.3847/1538-4357/acf5db}, \href {https://ui.adsabs.harvard.edu/abs/2023ApJ...958....8N} {958, 8}

\bibitem[\protect\citeauthoryear{{Nitschai} et~al.,}{{Nitschai} et~al.}{2024}]{Nitschai2024}
{Nitschai} M.~S.,  et~al., 2024, \mn@doi [\apj] {10.3847/1538-4357/ad5289}, \href {https://ui.adsabs.harvard.edu/abs/2024ApJ...970..152N} {970, 152}

\bibitem[\protect\citeauthoryear{{Noyola}, {Gebhardt}  \& {Bergmann}}{{Noyola} et~al.}{2008}]{Noyola2008}
{Noyola} E.,  {Gebhardt} K.,   {Bergmann} M.,  2008, \mn@doi [\apj] {10.1086/529002}, \href {https://scixplorer.org/abs/2008ApJ...676.1008N} {676, 1008}

\bibitem[\protect\citeauthoryear{{Noyola}, {Gebhardt}, {Kissler-Patig}, {L{\"u}tzgendorf}, {Jalali}, {de Zeeuw}  \& {Baumgardt}}{{Noyola} et~al.}{2010}]{Noyola2010}
{Noyola} E.,  {Gebhardt} K.,  {Kissler-Patig} M.,  {L{\"u}tzgendorf} N.,  {Jalali} B.,  {de Zeeuw} P.~T.,   {Baumgardt} H.,  2010, \mn@doi [\apjl] {10.1088/2041-8205/719/1/L60}, \href {https://ui.adsabs.harvard.edu/abs/2010ApJ...719L..60N} {719, L60}

\bibitem[\protect\citeauthoryear{{Pechetti} et~al.,}{{Pechetti} et~al.}{2024}]{Pechetti2024}
{Pechetti} R.,  et~al., 2024, \mn@doi [\mnras] {10.1093/mnras/stae294}, \href {https://ui.adsabs.harvard.edu/abs/2024MNRAS.528.4941P} {528, 4941}

\bibitem[\protect\citeauthoryear{{Perna} et~al.,}{{Perna} et~al.}{2023}]{Perna2023}
{Perna} M.,  et~al., 2023, \mn@doi [\aap] {10.1051/0004-6361/202346649}, \href {https://scixplorer.org/abs/2023A&A...679A..89P} {679, A89}

\bibitem[\protect\citeauthoryear{{Pfeffer}, {Lardo}, {Bastian}, {Saracino}  \& {Kamann}}{{Pfeffer} et~al.}{2021}]{Pfeffer2021}
{Pfeffer} J.,  {Lardo} C.,  {Bastian} N.,  {Saracino} S.,   {Kamann} S.,  2021, \mn@doi [\mnras] {10.1093/mnras/staa3407}, \href {https://ui.adsabs.harvard.edu/abs/2021MNRAS.500.2514P} {500, 2514}

\bibitem[\protect\citeauthoryear{{Robin}, {Reyl{\'e}}, {Derri{\`e}re}  \& {Picaud}}{{Robin} et~al.}{2003}]{Robin2003}
{Robin} A.~C.,  {Reyl{\'e}} C.,  {Derri{\`e}re} S.,   {Picaud} S.,  2003, \mn@doi [\aap] {10.1051/0004-6361:20031117}, \href {https://scixplorer.org/abs/2003A&A...409..523R} {409, 523}

\bibitem[\protect\citeauthoryear{{Saracino} et~al.,}{{Saracino} et~al.}{2025}]{Saracino2025}
{Saracino} S.,  et~al., 2025, \mn@doi [\mnras] {10.1093/mnras/staf465}, \href {https://scixplorer.org/abs/2025MNRAS.538.3189S} {538, 3189}

\bibitem[\protect\citeauthoryear{{Smith} et~al.,}{{Smith} et~al.}{2026}]{Smith2026}
{Smith} P.~J.,  et~al., 2026, \mn@doi [arXiv e-prints] {10.48550/arXiv.2611.15866}, \href {https://scixplorer.org/abs/2026arXiv261115866S} {p. arXiv:2611.15866}

\bibitem[\protect\citeauthoryear{{Souza} et~al.,}{{Souza} et~al.}{2026}]{Souza2026}
{Souza} S.~O.,  et~al., 2026, \mn@doi [\apj] {10.3847/1538-4357/ae930a}, \href {https://ui.adsabs.harvard.edu/abs/2026ApJ..1008..158S} {1008, 158}

\bibitem[\protect\citeauthoryear{{Space Telescope Science Institute}}{{Space Telescope Science Institute}}{2026}]{NIRSpecIFUDithers}
{Space Telescope Science Institute} 2026, NIRSpec {IFU} Dither and Nod Patterns, \href{https://jwst-docs.stsci.edu/jwst-near-infrared-spectrograph/nirspec-operations/nirspec-dithers-and-nods/nirspec-ifu-dither-and-nod-patterns}{JWST User Documentation}

\bibitem[\protect\citeauthoryear{Virtanen et~al.,}{Virtanen et~al.}{2020}]{Scipy2020}
Virtanen P.,  et~al., 2020, \mn@doi [Nature Methods] {10.1038/s41592-019-0686-2}, \href {https://rdcu.be/b08Wh} {17, 261}

\bibitem[\protect\citeauthoryear{{Wang} et~al.,}{{Wang} et~al.}{2026}]{Wang2026}
{Wang} Z.,  et~al., 2026, \mn@doi [arXiv e-prints] {10.48550/arXiv.2603.01041}, \href {https://ui.adsabs.harvard.edu/abs/2026arXiv260301041W} {p. arXiv:2603.01041}

\bibitem[\protect\citeauthoryear{{Wragg} et~al.,}{{Wragg} et~al.}{2024}]{Wragg2024}
{Wragg} F.,  et~al., 2024, \mn@doi [\mnras] {10.1093/mnras/stae2333}, \href {https://scixplorer.org/abs/2024MNRAS.535..781W} {535, 781}

\bibitem[\protect\citeauthoryear{{van de Ven}, {van den Bosch}, {Verolme}  \& {de Zeeuw}}{{van de Ven} et~al.}{2006}]{vandeVen2006}
{van de Ven} G.,  {van den Bosch} R.~C.~E.,  {Verolme} E.~K.,   {de Zeeuw} P.~T.,  2006, \mn@doi [\aap] {10.1051/0004-6361:20053061}, \href {https://ui.adsabs.harvard.edu/abs/2006A&A...445..513V} {445, 513}

\bibitem[\protect\citeauthoryear{{van der Marel} \& {Anderson}}{{van der Marel} \& {Anderson}}{2010}]{vanderMarel2010}
{van der Marel} R.~P.,  {Anderson} J.,  2010, \mn@doi [\apj] {10.1088/0004-637X/710/2/1063}, \href {https://ui.adsabs.harvard.edu/abs/2010ApJ...710.1063V} {710, 1063}

\makeatother
\end{thebibliography}

\input{output.bbl}



\appendix \section{Fast-Star Spectral Fits}\label{sec:appendix}

\begin{figure*} 
\centering \includegraphics[width=\textwidth]{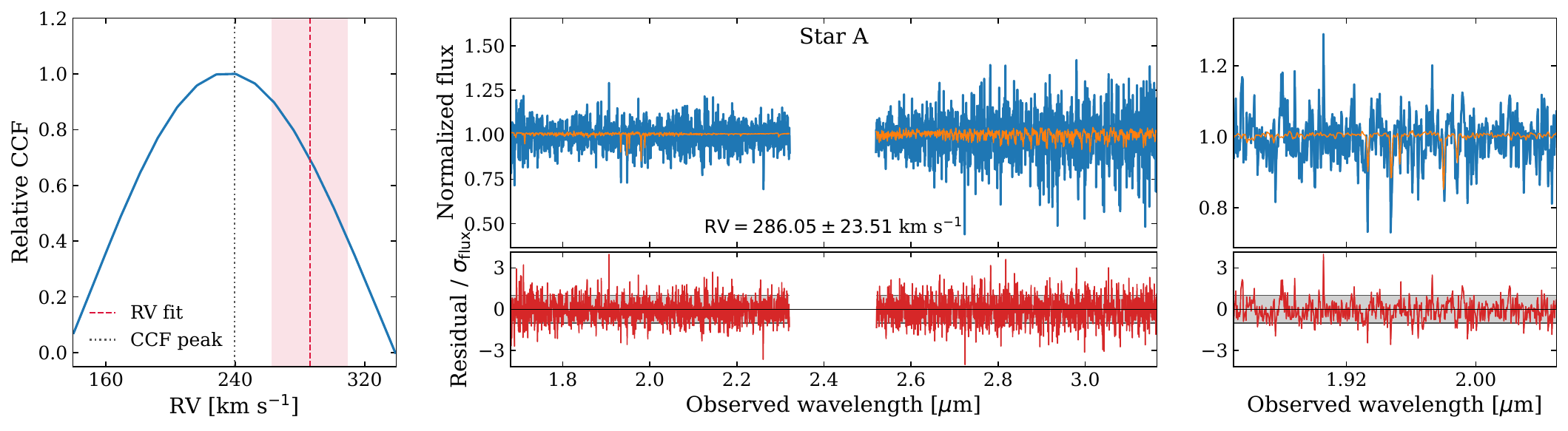} \caption{Spectral fit for Fast Star A (ID 532867).} 
\end{figure*} 

\begin{figure*} \centering \includegraphics[width=\textwidth]{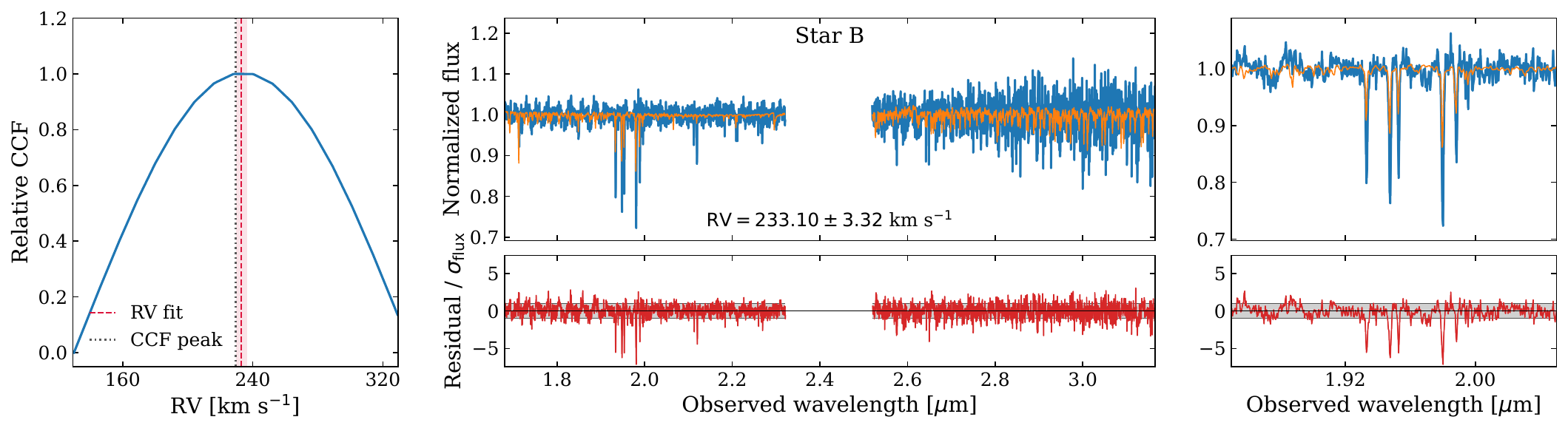} \caption{Spectral fit for Fast Star B (ID 475236).} 
\end{figure*}

\begin{figure*} \centering \includegraphics[width=\textwidth]{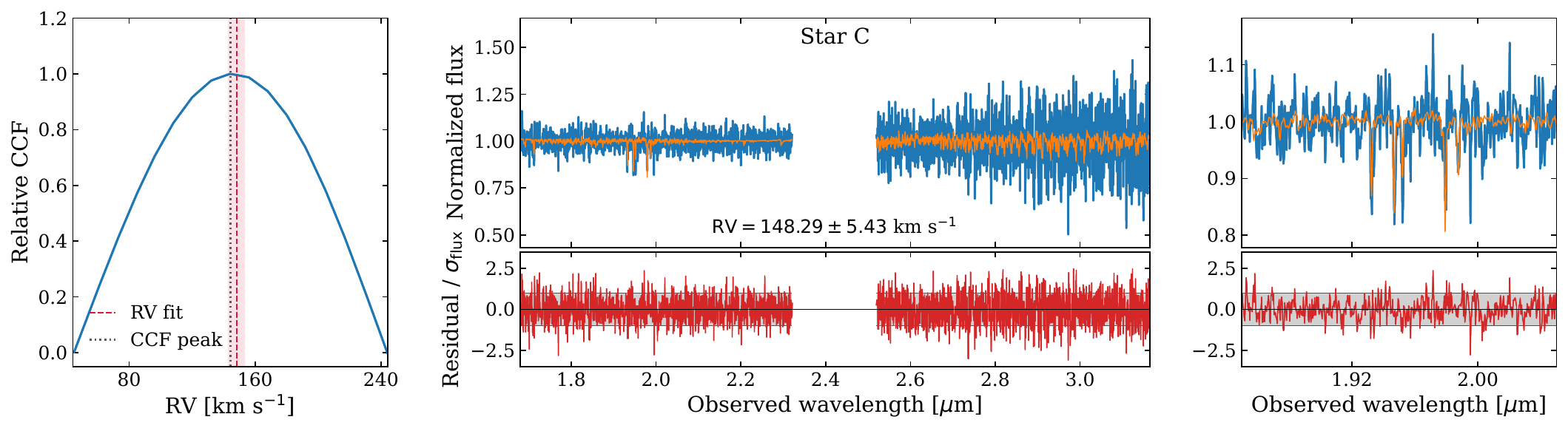} \caption{Spectral fit for Fast Star C (ID 1422379).} \end{figure*} 

\begin{figure*} \centering \includegraphics[width=\textwidth]{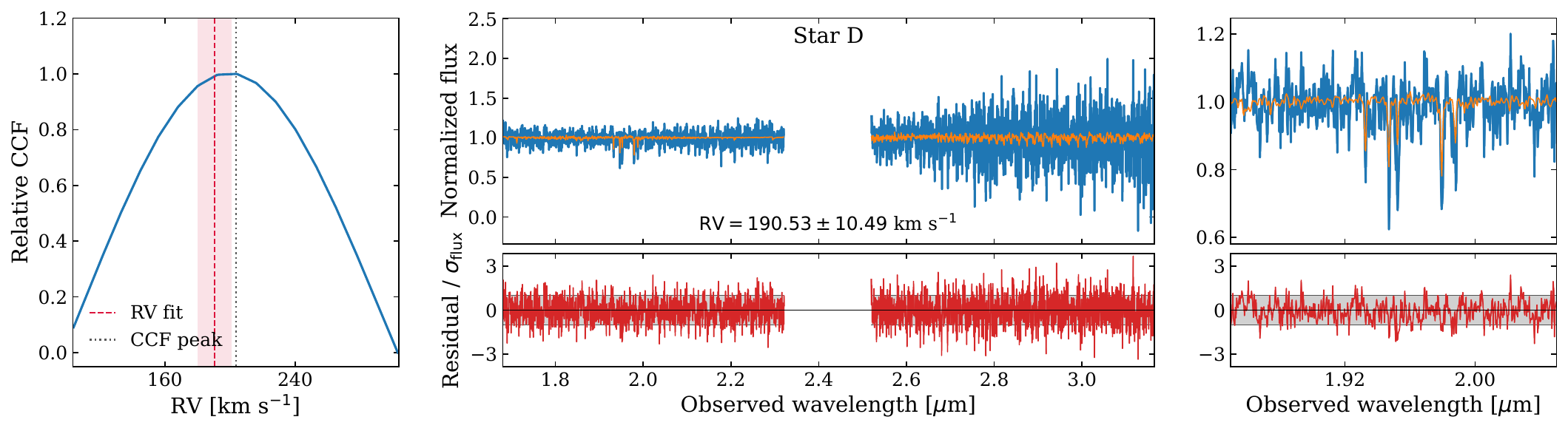} \caption{Spectral fit for Fast Star D (ID 476492).} \end{figure*} 

\begin{figure*} \centering \includegraphics[width=\textwidth]{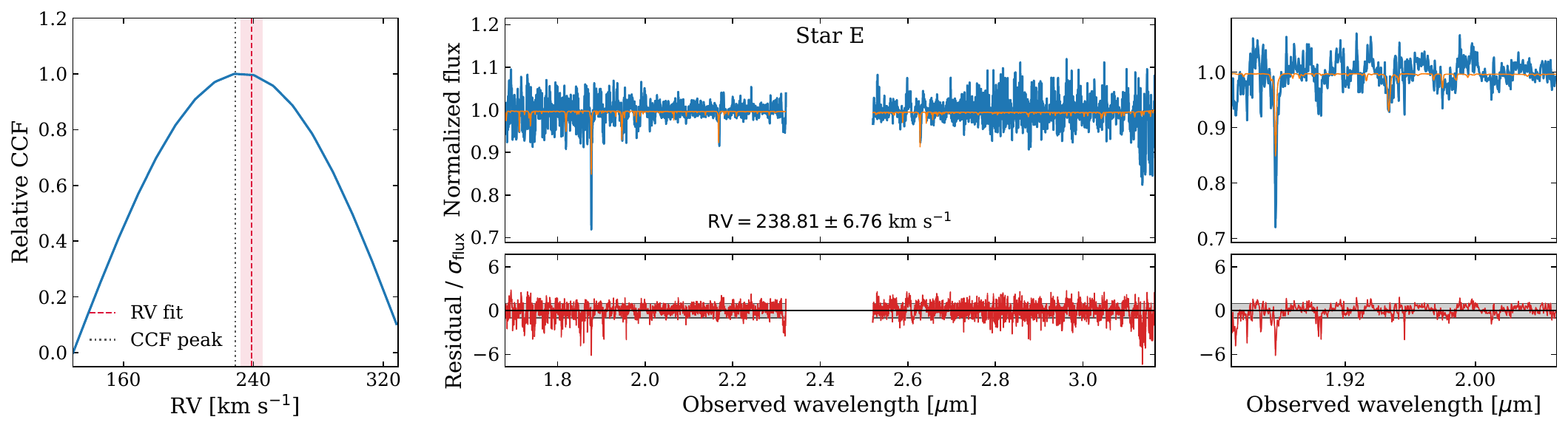} \caption{Spectral fit for Fast Star E (ID 509644).} \end{figure*} 

\begin{figure*} \centering \includegraphics[width=\textwidth]{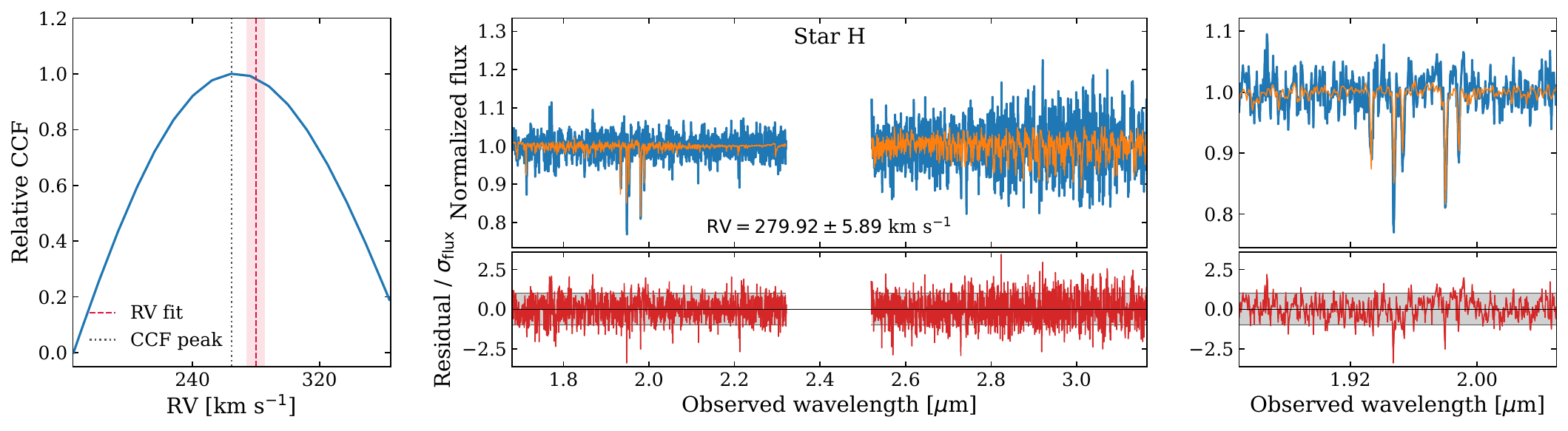} \caption{Spectral fit for Fast Star H (ID 509643).} \end{figure*} 

\begin{figure*} \centering \includegraphics[width=\textwidth]{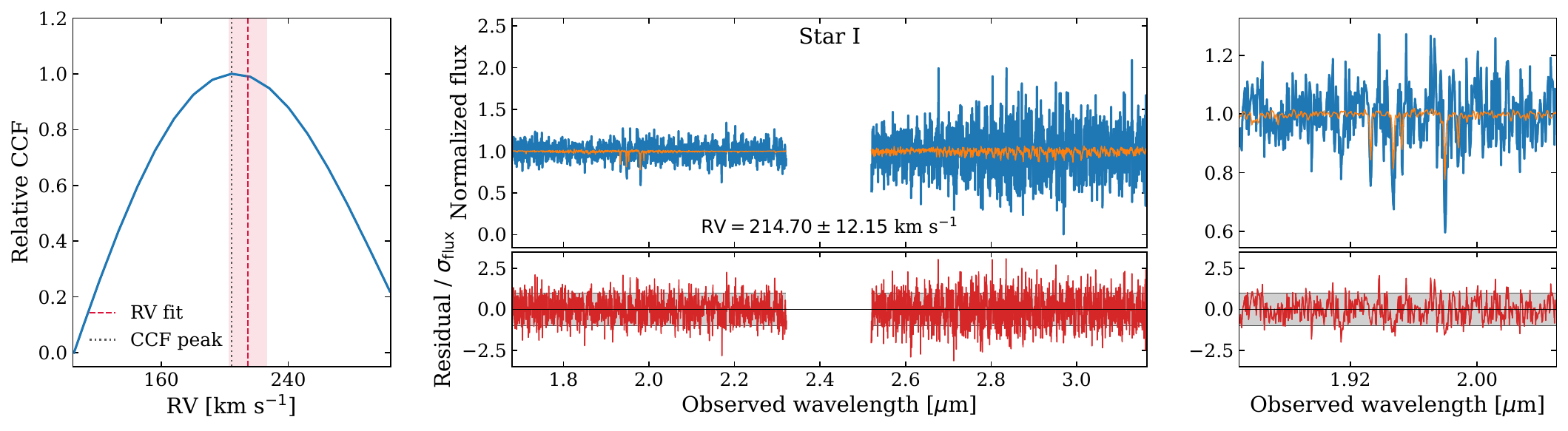} \caption{Spectral fit for Fast Star I (ID 1438945).} \end{figure*} 

\begin{figure*} \centering \includegraphics[width=\textwidth]{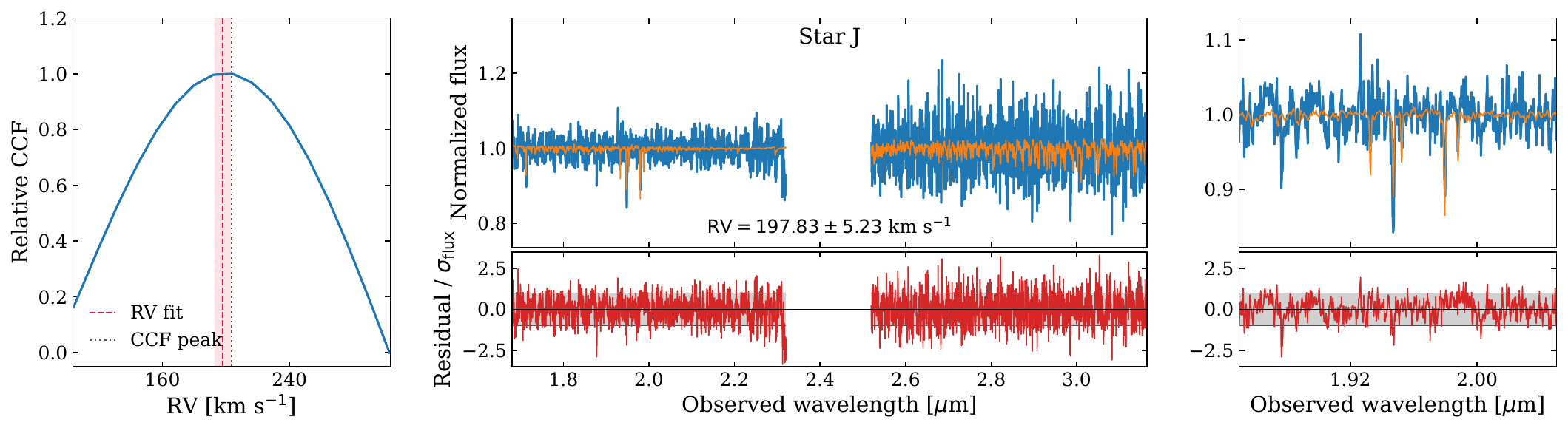} \caption{Spectral fit for Fast Star J (ID 475234).} \end{figure*} 

\begin{figure*} \centering \includegraphics[width=\textwidth]{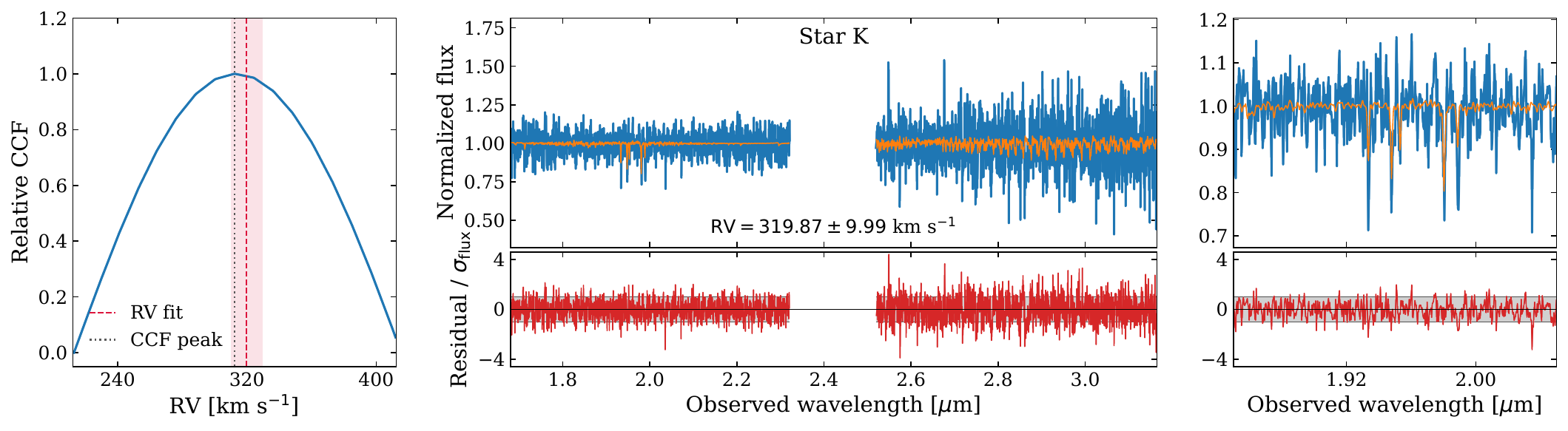} \caption{Spectral fit for Fast Star K (ID 1394577).} \end{figure*} 

\begin{figure*} \centering \includegraphics[width=\textwidth]{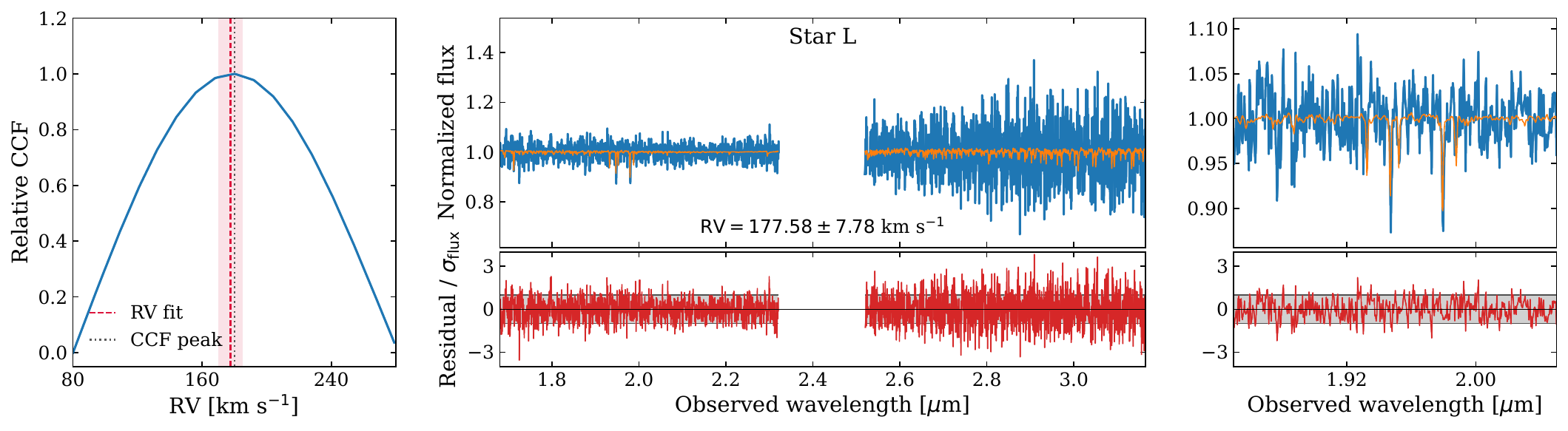} \caption{Spectral fit for Fast Star L (ID 542684).} \end{figure*}


\bsp	
\label{lastpage}
\end{document}